\documentclass{SciPost}

\hypersetup{
    colorlinks,
    linkcolor={red!50!black},
    citecolor={blue!50!black},
    urlcolor={blue!80!black}
}

\usepackage[bitstream-charter]{mathdesign}
\DeclareSymbolFont{usualmathcal}{OMS}{cmsy}{m}{n}
\DeclareSymbolFontAlphabet{\mathcal}{usualmathcal}

\fancypagestyle{SPstyle}{
\fancyhf{}
\lhead{\colorbox{scipostblue}{\bf \color{white} ~SciPost Physics Lecture Notes }}
\rhead{{\bf \color{scipostdeepblue} ~Submission }}

\fancyfoot[C]{\textbf{\thepage}}
}

\usepackage{enumitem}
\usepackage[most]{tcolorbox}

\definecolor{soft}{RGB}{90,90,90}
\newtcolorbox{keybox}[1][]{enhanced,
  colback=scipostblue!4!white,colframe=scipostdeepblue,
  boxrule=0.6pt,left=6pt,right=6pt,top=4pt,bottom=4pt,arc=2pt,#1}
\newtcolorbox{solbox}{enhanced,breakable,
  colback=scipostblue!2!white,colframe=scipostblue!35!white,
  boxrule=0.5pt,left=7pt,right=7pt,top=5pt,bottom=5pt,arc=2pt}

\newcommand{\dd}{\mathrm{d}}
\newcommand{\dt}{\partial_t}
\newcommand{\STr}{\operatorname{STr}}
\newcommand{\Tr}{\operatorname{Tr}}

\newcommand{\Gk}{\Gamma_k}
\newcommand{\Rk}{\mathcal{R}_k}

\newcommand{\half}{\tfrac12}
\newcommand{\MPl}{M_{\mathrm{Pl}}}
\newcommand{\refbox}[1]{\smallskip{\small\color{soft}\textit{References:} #1}}

\begin{document}

\pagestyle{SPstyle}

\begin{center}{\Large \textbf{\color{scipostdeepblue}{
Introduction to \\renormalization group methods in quantum gravity\\
}}}\end{center}

\begin{center}\textbf{
Renata Ferrero\textsuperscript{$\star$}
}\end{center}

\begin{center}
Institute for Theoretical Studies, ETH Zürich, Switzerland
\\[\baselineskip]
$\star$ \href{mailto:renata.ferrero@eth-its.ethz.ch}{\small renata.ferrero@eth-its.ethz.ch}

\end{center}

\begin{center}
	{\small\textit{Lecture notes for the MITP Summer School 2026\\
			\href{https://indico.mitp.uni-mainz.de/event/450/overview}{``Topics in Theoretical and
				Mathematical Physics''}, Erbacher Hof, Mainz, 12--24 July 2026}}
\end{center}

\section*{\color{scipostdeepblue}{Abstract}}
\textbf{\boldmath{These lecture notes introduce renormalization group methods in quantum gravity, with
emphasis on asymptotic safety. Since the free theory cannot serve as the ultraviolet
completion of a quantum field theory of the metric, Wilson's framework suggests an
alternative: a non-Gaussian fixed point with finitely many relevant directions. We develop
the functional renormalization group, from the exact flow equation to its application to
gravity in the Einstein--Hilbert truncation. In these lectures, we focus on the physical content of the fixed point: essential couplings, relational
observables and self-consistent running geometries. Throughout, we highlight the underlying
ideas, current developments and the relation to other approaches to quantum gravity.
}}

\vspace{\baselineskip}

\noindent\textcolor{white!90!black}{%
\fbox{\parbox{0.975\linewidth}{%
\textcolor{white!40!black}{\begin{tabular}{lr}%
  \begin{minipage}{0.6\textwidth}%
    {\small Copyright attribution to authors. \newline
    This work is a submission to SciPost Physics Lecture Notes. \newline
    License information to appear upon publication. \newline
    Publication information to appear upon publication.}
  \end{minipage} & \begin{minipage}{0.4\textwidth}
    {\small Received Date \newline Accepted Date \newline Published Date}%
  \end{minipage}
\end{tabular}}
}}
}

\vspace{10pt}
\noindent\rule{\textwidth}{1pt}
\tableofcontents
\noindent\rule{\textwidth}{1pt}
\vspace{10pt}

\phantomsection
\section*{Introduction}
\addcontentsline{toc}{section}{Introduction}
\label{sec:intro}

General relativity (GR) and quantum field theory (QFT) are  two pillars of fundamental
physics. GR describes gravity as the geometry of spacetime and has been tested from
sub-millimetre distances up to cosmological scales. QFT describes the other interactions, and
the Standard Model built on it agrees with experiment up to the highest energies reached at
colliders. Yet the two frameworks have not been combined into a single theory that holds at all
scales. At energies approaching the Planck scale, $\MPl\approx10^{19}\,\mathrm{GeV}$, the quantum
fluctuations of spacetime itself can no longer be neglected, and a quantum theory of gravity is
needed.

In these lectures we take the most conservative route towards such a theory. By ``quantum
gravity'' we will mean the attempt to quantize GR itself: a QFT of the metric, constrained by
diffeomorphism invariance, without abandoning the geometric principles of GR. The question is
whether this conservative starting point can nevertheless lead to a theory that remains
predictive at arbitrarily short distances. The renormalization group (RG) is the natural tool for
this question, because it describes how the description of a physical system changes with the
scale at which it is probed.
The scenario in which the answer is positive is known as asymptotic
safety~\cite{Weinberg:1980gg,Wetterich:1992yh,Reuter:1996cp, Percacci:2017fkn, Reuter:2019byg, Bonanno:2020bil}: at short distances the theory is controlled by an interacting fixed
point of the renormalization group flow. Its systematic investigation became possible with the
functional renormalization group (FRG)~\cite{Wetterich:1992yh,Reuter:1996cp,Saueressig:2023irs}, and it is the main
subject of these notes.

The notes grew out of three lectures and a tutorial given at the MITP Summer School 2026
``Topics in Theoretical and Mathematical Physics''. They are meant as a first introduction for
readers with a working knowledge of quantum field theory and general relativity; no previous
exposure to the functional renormalization group is assumed. They do not replace the existing
reviews~\cite{Niedermaier:2006wt,Percacci:2007sz,Reuter:2012id,Eichhorn:2018yfc,Bonanno:2020bil,Pawlowski:2020qer,Saueressig:2023irs, Ferrero:2025efd, Eichhorn:2026uqj}
and textbooks~\cite{Percacci:2017fkn,Reuter:2019byg}, to which we refer for complete derivations
and for the status of the field. The emphasis is instead on the logic of the approach and, in the
last lecture, on a question that goes beyond the search for a fixed point: which parts of a
renormalization group flow are physical, and how they are related to observables and to the
geometry of spacetime.

The notes are organized as follows. In \hyperref[sec:L1]{Lecture~1} we explain why a quantum field
theory of the metric calls for a non-Gaussian fixed point: we review the two obstructions met by
the standard quantization of the metric, the need for a background and the failure of the free
fixed point as an ultraviolet completion, we recast the problem in Wilson's theory space, and we
state the asymptotic safety conjecture.
\hyperref[sec:L2]{Lecture~2} is devoted to the development of the the functional renormalization group, from the effective
average action and its exact flow equation to the background field construction for gravity, and
follows the resulting flow from the Einstein--Hilbert truncation. In \hyperref[sec:L3]{Lecture~3} we ask what is physical at the fixed point: we
introduce essential couplings and relational observables, evaluate the flow on self-consistent
backgrounds, where spectral probes lead to a reassessment of the zero-point-energy argument for
the cosmological constant, and compare the continuum results with discrete approaches. In the
\hyperref[sec:tutorial]{tutorial} we guide the reader through three computations of a non-Gaussian
fixed point, with solutions. Each
lecture ends with a short summary and a guide to the literature.

\paragraph{Conventions.} $\hbar=c=1$; Euclidean signature unless stated; spacetime dimension
$d$ (physically $d=4$); metric signature for Lorentzian parts $(-+++)$.
$\MPl^2 = 1/G$ up to convention. The RG ``time'' is $t=\ln(k/k_0)$, so $\dt = k\,\dd/\dd k$,
and $k$ runs from the UV ($k\to\infty$) to the IR ($k\to 0$).

\section{Lecture 1 --- Why quantum gravity needs a fixed point}\label{sec:L1}

This first lecture explains why a quantum field theory of the metric is not straightforward to
construct and what a consistent ultraviolet completion would look like. We begin with what goes wrong when the metric is quantized in the standard way, as small
fluctuations around a fixed background. Two difficulties appear. The first is conceptual: the
construction needs a background spacetime to get started, whereas in gravity spacetime is the
very thing that fluctuates. The second is the ultraviolet problem: Newton's constant has negative
mass dimension, so the free theory is not a consistent starting point at short distances, and
the expansion around it requires more and more counterterms. We then introduce Wilson's view of renormalization, in which
a theory is a trajectory in the space of all possible actions and a fundamental theory is one
whose trajectory reaches a fixed point at short distances. Asymptotic safety is the proposal
that gravity has such a fixed point at non-vanishing interaction strength, a so-called
non-Gaussian fixed point. We close with a question that is special to gravity: how to define a
scale at all when the metric, which measures distances, is itself fluctuating.

\subsection{Two obstructions: the background and the ultraviolet}

The standard difficulties of quantum gravity are best viewed together. The first concerns how
the theory is usually formulated: one introduces a background geometry even though the geometry
should be dynamical. This is not special to perturbation theory and will stay with us in Lecture \ref{sec:L2}. The second concerns the ultraviolet: power counting and explicit loop calculations
show that the free theory, the Gaussian fixed point, cannot serve as an ultraviolet completion
in four dimensions.

\paragraph{Background dependence.}

In ordinary quantum field theory, one typically begins with a fixed spacetime geometry and quantizes fields defined on that background. This is natural for scalar fields, fermions, and gauge fields in Minkowski space. Gravity is fundamentally different: the metric is not simply another field living on spacetime, but the dynamical object that determines spacetime geometry itself.

The classical dynamics are governed by the Einstein--Hilbert action,
\begin{equation}
	S_{\mathrm{EH}}[g]
	=
	\frac{1}{16\pi G}
	\int \dd^d x\,\sqrt{g}\,\big(2\Lambda - R\big).
	\label{eq:EH}
\end{equation}
Classically, the geometry is determined dynamically by Einstein's equations,
\begin{equation}
	G_{\mu\nu}+\Lambda g_{\mu\nu}
	=
	8\pi G\,T_{\mu\nu}.
\end{equation}
Accordingly, there is no preferred background metric in the formulation of the theory: the
geometry is an \emph{output} of the dynamics, not an input.

Standard perturbative quantum gravity begins by introducing one. According to the background field method~\cite{DeWitt:1967ub,Abbott:1980hw}, one splits the full metric as
\begin{equation}
	g_{\mu\nu}
	=
	\bar g_{\mu\nu}
	+
	\sqrt{32\pi G}\,h_{\mu\nu},
	\label{eq:linear_split}
\end{equation}
or, on flat space,
\begin{equation}
	g_{\mu\nu}
	=
	\eta_{\mu\nu}
	+
	\kappa h_{\mu\nu},
	\qquad
	\kappa^2=32\pi G.
\end{equation}
The field $h_{\mu\nu}$ is then quantized as the graviton.

This split is useful but conceptually delicate. The background metric $\bar g_{\mu\nu}$ is introduced only to define propagators, gauge fixing, Feynman rules, and momentum. In principle it should carry no physical significance for observables. Nevertheless, intermediate quantities generally depend on $\bar g_{\mu\nu}$ and $h_{\mu\nu}$ separately rather than only on the full metric $g_{\mu\nu}=\bar g_{\mu\nu}+h_{\mu\nu}$.

This is the first sense in which standard perturbation theory is not manifestly background
independent. The background field method should therefore be understood as a calculational
construction rather than as the introduction of a preferred geometry: one first chooses an
arbitrary background, quantizes the fluctuations relative to it, and only afterwards imposes
conditions that remove any physical dependence on this auxiliary choice. In this sense the
background is a device for organizing the quantum theory, not part of its physical input.

The issue regarding the background is conceptual, but it is not the only obstruction. Even after one
accepts the split as a calculational device, the dimensions of the gravitational coupling imply
a second and independent difficulty.

\paragraph{Power counting and perturbative non-renormalizability.}\label{sec:power_counting}

Let us now turn to the more familiar perturbative problem.

In units $\hbar=c=1$, the metric is dimensionless, while
\begin{equation}
	[\dd^d x]=-d,
	\qquad
	[R]=2.
\end{equation}
Therefore Newton's constant has mass dimension
\begin{equation}
	[G]=2-d.
\end{equation}
In four dimensions,
\begin{equation}
	[G]=-2,
	\qquad
	G=\MPl^{-2}.
\end{equation}
The dimensionless strength of gravity at an energy scale $E$ is therefore
\begin{equation}
	G E^2
	\sim
	\left(\frac{E}{\MPl}\right)^2.
\end{equation}
This explains why quantum gravity is weak at low energies and strong at the Planck scale.

Expanding the Einstein--Hilbert action in powers of the graviton gives schematically
\begin{equation}
	S_{\rm EH}
	\sim
	\int \dd^4x\,
	\left[
	h\,\partial^2 h
	+
	\kappa h^2\partial^2 h
	+
	\kappa^2 h^3\partial^2 h
	+
	\ldots
	\right].
	\label{eq:graviton_interactions}
\end{equation}
All interaction vertices contain derivatives and powers of the dimensionful coupling
$\kappa$. Consequently, the UV behaviour worsens at higher loop order.

In fact, one expects four-derivative counterterms at one loop, six-derivative counterterms at two
loops, and increasingly many higher-derivative counterterms at higher loops.
Perturbation theory around the free graviton theory is therefore not closed under renormalization.

\paragraph{What perturbation theory actually tells us.}

Treated as an effective field theory, gravity is predictive at energies well below the Planck
scale: loop corrections are well defined and can be computed~\cite{Donoghue:1994dn,Bjerrum-Bohr:2002gqz,Burgess:2003jk}.
What fails is the attempt to define the ultraviolet theory by expanding around the Gaussian
fixed point with only finitely many couplings. Explicit loop calculations show how: they
identify the counterterms that occur, clarify the special status of one loop, and locate the
first unavoidable pure-gravity divergence at two loops. The first orders confirm the
power-counting expectation, with one instructive exception.

For pure gravity without cosmological constant, the one-loop divergence computed by
't Hooft and Veltman~\cite{tHooft:1974toh} is proportional to curvature-squared invariants,
\begin{equation}
	\Gamma^{(1)}_{\rm div}
	=
	\frac{1}{8\pi^2(d-4)}
	\int\dd^4x\,\sqrt{g}
	\left(
	\frac{1}{120}R^2
	+
	\frac{7}{20}R_{\mu\nu}R^{\mu\nu}
	\right).
	\label{eq:thooft_veltman}
\end{equation}
On the pure-gravity equations of motion,
\begin{equation}
	R_{\mu\nu}=0,
\end{equation}
this vanishes. In four dimensions this is tied to the Gauss--Bonnet identity and to the fact
that terms proportional to the equations of motion can be removed by local field redefinitions.
Thus pure gravity is one-loop finite on shell.

This cancellation is accidental. Once matter is coupled to gravity, the one-loop divergences
are no longer removable in this way~\cite{tHooft:1974toh,Deser:1974cz}. For pure gravity itself, the  obstruction appears
at two loops, where Goroff and Sagnotti~\cite{Goroff:1985th,vandeVen:1991gw} found
\begin{equation}
	\Gamma^{(2)}_{\rm div}
	=
	\frac{1}{(4\pi)^4}
	\frac{209}{2880}
	\frac{1}{d-4}
	\int\dd^4x\,\sqrt{g}\;
	C_{\mu\nu}{}^{\rho\sigma}
	C_{\rho\sigma}{}^{\alpha\beta}
	C_{\alpha\beta}{}^{\mu\nu}.
	\label{eq:goroff_sagnotti}
\end{equation}
This Weyl-cubed invariant does not vanish on shell and is not proportional to the classical
equations of motion. It is therefore a  new physical counterterm.

The important point is that new independent couplings are required at successive orders in the
expansion about the Gaussian fixed point. This is what ``perturbatively non-renormalizable''
means: the free theory cannot serve as the ultraviolet completion of gravity with finitely many
parameters. It is a statement about this particular fixed point, not about perturbation theory
as a method.

We now reinterpret the previous result in RG language.  Define the
dimensionless Newton coupling
\begin{equation}
	g(k)
	=
	G(k)\,k^{d-2},
	\label{eq:dimensionless_newton}
\end{equation}
where $k$ is the RG scale, with the dimension of a mass. 
Near the Gaussian fixed point,
\begin{equation}
	g_*=0,
\end{equation}
the beta function begins with canonical scaling:
\begin{equation}
	\beta_g
	=
	k\frac{\dd g}{\dd k}
	=
	(d-2)g+\ldots .
	\label{eq:canonical_beta_g}
\end{equation}
In four dimensions,
\begin{equation}
	\beta_g=2g+\ldots .
\end{equation}
Thus the Gaussian fixed point is UV-repulsive in the Newton direction. Unless $g=0$ exactly,
the dimensionless gravitational coupling grows toward the UV.

This is the RG form of perturbative non-renormalizability. Around the Gaussian fixed point,
the negative mass dimension of $G$ implies that infinitely many higher-derivative operators are
needed as independent input data.

\begin{keybox}
``Perturbatively non-renormalizable'' is a statement about the scaling of couplings near a
Gaussian fixed point, here that of the Einstein--Hilbert action: Newton's coupling is
irrelevant there, so the free theory cannot be reached in the ultraviolet with finitely many
parameters. This does not imply that no predictive quantum theory exists. It tells us that, if a UV
completion exists, its fixed point should not be the free one.
\end{keybox}

\subsection{Wilsonian coarse graining and geometric construction}\label{sec:wilson}

The diagnosis of the previous subsection excludes the free theory as the ultraviolet
completion of gravity. Wilson's construction~\cite{Wilson:1971bg,Wilson:1973jj} supplies
the broader framework: instead of asking whether a finite list of couplings closes order by
order around the Gaussian fixed point, one asks how the entire effective description of a
system changes with the resolution at which it is probed. This subsection is
about that RG logic. The specifically gravitational problem of defining a notion of
resolution when the metric itself fluctuates is postponed to the final subsection.

\paragraph{Blocking, fixed points, and the continuum limit.}

The Wilsonian viewpoint begins with a simple physical observation: the appropriate description of
a system depends on the scale at which it is probed. Rather than providing a method for
subtracting divergences, the renormalization group relates descriptions at different resolutions
by systematically integrating out short-distance degrees of freedom. This idea originates in
Kadanoff's blocking picture~\cite{Kadanoff:1966wm}, in which microscopic variables are averaged over small regions to
produce an effective description in terms of collective, coarse-grained degrees of freedom. In a
spin system, for example, one replaces many microscopic spins by a block spin. The couplings of
the effective Hamiltonian change because short-distance fluctuations have been integrated out, and
repeating the procedure generates a flow in the space of possible effective Hamiltonians. The
central question is then not whether a particular coupling is divergent, but how the effective
description as a whole changes with scale.

The blocking transformation has two conceptual steps. First, one integrates out short-distance
degrees of freedom. Second, one rescales lengths and fields so that the coarse-grained system can
be compared with the original one. A fixed point is reached when this operation brings the system
back to itself. Thus, in Wilson's language,
\begin{equation}
	\text{fixed point}
	\qquad\Longleftrightarrow\qquad
	\text{invariance under coarse graining and rescaling}.
\end{equation}

\begin{figure}[h]
	\centering
	\includegraphics[width=.3\textwidth]{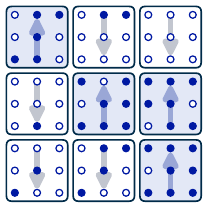}
	\caption{Kadanoff block-spin transformation: microscopic spins (small circles) are averaged
	over blocks (squares), producing an effective description in terms of block spins. After
	rescaling lengths and fields, the coarse-grained system can be compared with the original one.}
	\label{fig:kadanoff}
\end{figure}

The relation between fixed points and continuum quantum field theories is most transparent at a
second-order phase transition. Near such a transition, the correlation length $\xi$ becomes much
larger than the microscopic length scale $a$,
\begin{equation}
	\frac{\xi}{a}\longrightarrow\infty ,
	\label{eq:xi_over_a}
\end{equation}
where $a$ may represent a lattice spacing or any other short-distance regulator. Although the
theory is defined microscopically at the scale $a$, fluctuations remain correlated over distances
of order $\xi$. As the critical point is approached, the system therefore loses sensitivity to the
details of the microscopic cutoff.

This is what makes a continuum limit possible. One sends
\begin{equation}
	a\longrightarrow 0
	\label{eq:a_to_zero}
\end{equation}
while keeping physical distances fixed relative to $\xi$. Since $\xi/a$ diverges, infinitely many
microscopic degrees of freedom fit inside a finite physical correlation length. The resulting
theory can then describe physics at arbitrarily short distances without retaining the details of
the original regularization.

From the critical phenomena viewpoint, a second-order transition corresponds to a fixed point. Repeated coarse
graining drives the system toward a scale-invariant regime, and the divergence of $\xi$ expresses
the absence of an intrinsic length scale at criticality; the critical exponents are determined by
the linearized RG flow near the fixed point. Nothing in this argument is tied to a lattice, and we
will meet it again in Lecture~3 as the criterion that discrete formulations of quantum gravity
have to satisfy.

\paragraph{Theory space.}

The same logic applies to quantum field theory once one introduces a running coarse-graining scale
$k$ and follows the action functional that describes physics at the resolution $k^{-1}$.
Lecture~\ref{sec:L2} constructs such a functional explicitly and derives its exact flow equation. For the
present argument we only need its kinematics, namely the space in which it moves.

Wilson's renormalization group thereby changes the organizing principle of quantum field theory.
Rather than asking whether a finite set of couplings is closed under perturbation theory around
the free action, one considers the flow of \emph{all} couplings compatible with the field content
and the symmetries. In principle every such operator is generated, so a scale-dependent action
takes the form
\begin{equation}
	\Gamma_k
	=
	\sum_i G_i(k)\,\mathcal O_i .
	\label{eq:operator_expansion}
\end{equation}
The set of all admissible action functionals defines an infinite-dimensional theory space
$\mathcal T$. Each action is a point in this space, and the couplings serve as coordinates
relative to a chosen basis of operators $\mathcal O_i$. Changing the coarse-graining scale moves
this point through theory space and thereby defines an RG trajectory. Introducing dimensionless
couplings
\begin{equation}
	g_i(k)
	=
	k^{-d_i}G_i(k),
	\label{eq:dimensionless_couplings}
\end{equation}
where $d_i$ is the canonical mass dimension of $G_i$, the trajectory is governed by the beta
functions
\begin{equation}
	\partial_t g_i
	=
	\beta_i(g),
	\qquad
	\partial_t = k\frac{\dd}{\dd k},
	\label{eq:beta_def}
\end{equation}
which define a vector field on $\mathcal T$ whose integral curves are the RG trajectories.

\begin{figure}[h]
	\centering
	\includegraphics[width=.6\textwidth]{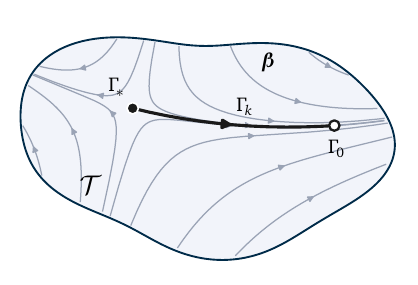}
	\caption{Illustration of theory space $\mathcal{T}$ and its geometric structures. By
	definition, theory space consists of all action functionals that can be constructed from a
	specified field content and that respect the imposed symmetries. The beta functions
	$\boldsymbol{\beta}$ define a vector field on $\mathcal{T}$, whose integral curves are the
	renormalization group trajectories. By convention, the arrows point toward decreasing
	coarse-graining scale $k$, corresponding to the progressive integration of fluctuation modes.
	The black solid curve represents one such RG trajectory. In the example shown, the trajectory
	emanates from a fixed point $\Gamma_*$ with one UV-attractive and one UV-repulsive
	eigendirection. Its endpoint at $k=0$ is the full quantum effective action $\Gamma_0$.}
	\label{fig:theoryspace}
\end{figure}

In gravity the field content is the metric and the symmetry is diffeomorphism invariance, so the
basis $\{\mathcal O_i\}$ in \eqref{eq:operator_expansion} consists of diffeomorphism-invariant
functionals,
\begin{equation}
	\int\sqrt{g},
	\qquad
	\int\sqrt{g}\,R,
	\qquad
	\int\sqrt{g}\,R^2,
	\qquad
	\int\sqrt{g}\,R_{\mu\nu}R^{\mu\nu},
	\qquad
	\int\sqrt{g}\,R^3,
	\qquad
	\ldots
	\label{eq:grav_basis}
\end{equation}
Already this list makes the difficulty visible: the gravitational theory space is infinite
dimensional, and perturbative renormalizability would be the statement that the flow closes on a
finite subset of it near $g_i=0$. Wilson's framework asks a   more useful question
instead.

\paragraph{Fixed points, scaling, and the UV critical surface.}

A fixed point of \eqref{eq:beta_def} is a zero of this vector field,
\begin{equation}
	\beta_i(g_*)=0
	\qquad
	\text{for all }i ,
	\label{eq:fixed_point}
\end{equation}
and it has an immediate physical meaning: it is a scale-invariant theory. All dimensionless
couplings stop running, so the effective description no longer changes under coarse graining and
rescaling. The theory has no intrinsic scale when expressed in units of $k$, and it looks the same
when probed at different resolutions.

This does not mean that all dimensionful quantities are constant; they can still scale with their
canonical dimensions. If the dimensionless Newton coupling \eqref{eq:dimensionless_newton}
approaches a fixed point value $g_*$, then
\begin{equation}
	G(k)\sim g_*\,k^{2-d},
	\qquad
	\text{and in } d=4:
	\qquad
	G(k)\sim \frac{g_*}{k^2}.
\end{equation}
The dimensionful Newton coupling tends to zero at high RG scale, while the dimensionless
interaction strength remains finite. For gravity this has a particularly direct reading. Since the
metric determines lengths and momenta, a scale-invariant gravitational fixed point describes a
regime in which quantum spacetime has no preferred microscopic length scale: the UV theory is an
interacting scale-invariant regime of quantum geometry.

Near such a point one linearizes the flow,
\begin{equation}
	\partial_t g_i
	=
	\sum_j B_{ij}(g_j-g_{j*})
	+
	\ldots,
	\qquad
	B_{ij}
	=
	\frac{\partial\beta_i}{\partial g_j}\bigg|_{g_*}.
	\label{eq:stability_matrix}
\end{equation}
If the eigenvalues of $B$ are $-\theta_I$ with eigenvectors $v_i^I$, then
\begin{equation}
	g_i(k)
	=
	g_{i*}
	+
	\sum_I C_I v_i^I
	\left(\frac{k}{k_0}\right)^{-\theta_I}.
\end{equation}
Since $B$ need not be symmetric, the critical exponents may be complex, and it is their real
part that decides the classification:
\begin{itemize}
	\item $\mathrm{Re}\,\theta_I>0$: UV-attractive, called \emph{relevant}; the deviation from the
	fixed point grows towards the IR;
	\item $\mathrm{Re}\,\theta_I<0$: UV-repulsive, called \emph{irrelevant}; the deviation
	shrinks towards the IR;
	\item $\mathrm{Re}\,\theta_I=0$: \emph{marginal}; the linear analysis is inconclusive and
	nonlinear terms decide.
\end{itemize}

Fixed points themselves are classified accordingly. At a \emph{Gaussian} fixed point the critical
exponents are the canonical mass dimensions, $\theta_I=d_i$ for all $i$. At a
\emph{non-Gaussian}, interacting fixed point there is at least one direction with
$\theta_I\neq d_i$: quantum fluctuations modify the scaling. Such a fixed point need
not be strongly coupled: if its exponents stay close to the canonical ones it can be found in
perturbation theory, as the examples of Section~\ref{sec:AS} and of the tutorial show.

This leads to a generalized notion of renormalizability, often called \emph{non-perturbative
renormalizability} because it does not refer to an expansion around the free theory: a consistent quantum field
theory is defined by a \emph{complete} RG trajectory, i.e.\ one that can be followed for all
$k$ and that ends at a fixed point as $k\to\infty$.

The set of trajectories that reach the fixed point as $k\to\infty$ is the UV critical surface
$\mathcal S_{\rm UV}$, and its dimension is the number of relevant directions. Predictivity is
therefore not the requirement that the action contain finitely many operators, but that the scale-invariant fixed point theory admit only finitely many relevant
deformations. If $\dim\mathcal S_{\rm UV}<\infty$, one does not need to know infinitely many
couplings: fixing the finitely many relevant ones by experiment determines the whole trajectory.

\begin{figure}[h]
	\centering
	\includegraphics[width=.45\textwidth]{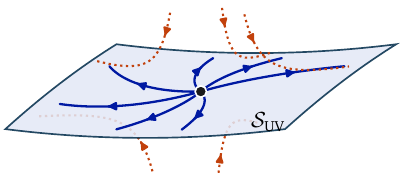}
	\caption{The UV critical surface $\mathcal S_{\rm UV}$: trajectories lying in it (solid) are
	pulled into the fixed point as $k\to\infty$, while trajectories off the surface (dotted)
	are repelled along the irrelevant directions.}
	\label{fig:critical_surface}
\end{figure}

At a Gaussian fixed point, $g_{i*}=0$, the critical exponents are determined by canonical
dimensions. This reproduces the usual perturbative classification:
\begin{center}
	\begin{tabular}{ccl}
		positive mass dimension & $\Rightarrow$ & relevant / super-renormalizable,\\
		zero mass dimension     & $\Rightarrow$ & marginal / renormalizable,\\
		negative mass dimension & $\Rightarrow$ & irrelevant / non-renormalizable.
	\end{tabular}
\end{center}
Wilson's construction is more general because the ultraviolet fixed point need not be Gaussian.
It may instead be interacting, with
\begin{equation}
g_{i*}\neq 0.
\end{equation}
In that case the critical exponents are not fixed by canonical dimensions alone: quantum
fluctuations generate anomalous contributions and can change the scaling of operators. This is
the possibility left open by the power-counting argument of
Section~\ref{sec:power_counting}.
For gravity, the question is therefore whether the flow has such an interacting fixed point
in the ultraviolet, with only finitely many relevant directions. 

A non-Gaussian fixed point is often associated with ``non-perturbative renormalizability''. The term can
mislead: it does not mean that the fixed point couplings are large or that perturbation
theory is unavailable, only that the ultraviolet theory is not the free one. The
Wilson--Fisher fixed point in $4-\epsilon$ dimensions and gravity in $2+\epsilon$ dimensions
are interacting fixed points under perturbative control. Whether the gravitational fixed
point in four dimensions can be described by a perturbative expansion is a separate,
quantitative question~\cite{Martini:2022sll,Falls:2024noj}.

\paragraph{Universality.}

Fixed points are also the origin of universality. Many different microscopic actions can flow
toward the same fixed point. Their long-distance or short-distance behaviour is then governed by
the same critical exponents and scaling laws, independently of many microscopic details, and only
the relevant directions distinguish different theories in the same universality class.

This is why predictivity does not require knowing infinitely many microscopic couplings. Near a
fixed point, irrelevant couplings are attracted to fixed functions of the relevant ones. If the
number of relevant directions is finite, the continuum theory is described by finitely many
physical parameters, even though the action contains infinitely many symmetry-allowed operators.
Universality is also what will make it possible, in Lecture \ref{sec:L3}, to compare the continuum flow with
approaches that use entirely different microscopic variables.

\paragraph{Correlation functions.} Critical exponents are not only properties of the linearized RG flow. They determine how
correlation functions behave near a fixed point. Let $\mathcal O_a$ be a scaling operator with
scaling dimension $\Delta_a$. At a scale-invariant fixed point, its connected two-point function
has the form
\begin{equation}
	\langle \mathcal O_a(x)\mathcal O_a(0)\rangle_{\mathrm c}
	\propto
	\frac{1}{|x|^{2\Delta_a}},
\end{equation}
up to tensor structures and possible operator mixing.

The scaling dimensions are related to the eigenvalues of the linearized RG flow. If
$\theta_a$ denotes the critical exponent associated with the coupling multiplying
$\mathcal O_a$, then
\begin{equation}
	\Delta_a=d-\theta_a,
\end{equation}
provided the operator and coupling have been normalized as a conjugate pair. Relevant
directions, $\theta_a>0$, therefore correspond to operators with $\Delta_a<d$.

Away from the fixed point, the correlation length $\xi$ introduces a second scale, and the
two-point function takes the scaling form
\begin{equation}
	\langle \mathcal O_a(x)\mathcal O_a(0)\rangle_{\mathrm c}
	=
	\frac{1}{|x|^{2\Delta_a}}
	F_a\!\left(\frac{|x|}{\xi}\right).
\end{equation}
The function $F_a$ approaches a constant for $|x|\ll\xi$, where fixed point scaling is visible,
and decays when $|x|\gg\xi$.

For the fundamental field, one conventionally writes
\begin{equation}
	\langle \phi(x)\phi(0)\rangle
	\propto
	\frac{1}{|x|^{d-2+\eta}},
\end{equation}
so that
\begin{equation}
	\Delta_\phi=\frac{d-2+\eta}{2}.
\end{equation}
The anomalous dimension $\eta$ is thus directly measurable through the departure of the
two-point function from its canonical power law.

This connection is important in quantum gravity. Critical exponents characterize the local
geometry of theory space near the fixed point, while correlation functions provide the bridge
toward quantities with a more direct physical interpretation. Establishing this bridge requires
care, however, because local fields and coordinate separations are not themselves
diffeomorphism-invariant observables.

\begin{keybox}
\textbf{Wilsonian lesson.}
The fundamental object is an RG trajectory in theory space. A continuum quantum field theory is
obtained when this trajectory emanates from a fixed point. At the fixed point the theory is
scale invariant: all dimensionless couplings stop running. The theory is predictive if the UV
critical surface has finite dimension:
\begin{equation}
\text{number of independent parameters}
=
\dim\mathcal S_{\rm UV}.
\end{equation}
\end{keybox}

\subsection{Asymptotic safety and the non-Gaussian fixed point}\label{sec:AS}

With the Wilsonian language in place, the ultraviolet question can be stated geometrically in
theory space. A quantum field theory is UV complete when its trajectory approaches a fixed
point as the cutoff is removed; predictivity is determined by the dimensionality of the
associated UV critical surface.

\begin{keybox}
	\textbf{Asymptotic Safety.}
	Quantum gravity is asymptotically safe if its RG flow possesses a non-Gaussian fixed point with
	a finite-dimensional UV critical surface.
\end{keybox}

The proposal goes back to Weinberg (1979)~\cite{Weinberg:1980gg}. Its physical content is that observables, such as
scattering amplitudes, remain finite and well defined even at energies $E\gg\MPl$, because the
dimensionless couplings approach finite fixed point values instead of growing without bound.

This means that the infinitely many couplings in the gravitational action are not all free.
Along the UV critical surface, all irrelevant couplings are fixed functions of the finitely many
relevant ones.

Thus asymptotic safety has two logically separate requirements:
\begin{enumerate}
	\item \textbf{UV completeness:} the RG trajectory reaches a fixed point as $k\to\infty$;
	\item \textbf{predictivity:} the fixed point has finitely many relevant directions.
\end{enumerate}

A minimal example keeps Newton's coupling and the cosmological constant. Define
\begin{equation}
	g(k)=G(k)k^{d-2},
	\qquad
	\lambda(k)=\frac{\Lambda(k)}{k^2}.
	\label{eq:g_lambda}
\end{equation}
Writing the scale-dependent Newton coupling as
\begin{equation}
	G_k=\frac{\bar G}{Z_N(k)},
\end{equation}
where $Z_N(k)$ is the graviton wave-function renormalization, the dimensionless coupling is
\begin{equation}
	g(k)=k^{d-2}G_k.
\end{equation}
Its beta function then takes the general form
\begin{equation}
	\beta_g
	=
	\big(d-2+\eta_N\big)g,
	\label{eq:beta_g_eta}
\end{equation}
where
\begin{equation}
	\eta_N
	=
	-\dt\ln Z_N
\end{equation}
is the anomalous dimension associated with Newton’s coupling.

At a non-Gaussian fixed point with $g_*\neq0$, equation \eqref{eq:beta_g_eta} implies
\begin{equation}
	\eta_N(g_*,\lambda_*)=2-d.
\end{equation}
In four dimensions this gives
\begin{equation}
	\eta_N=-2.
\end{equation}
The anomalous dimension exactly compensates the canonical scaling of Newton's coupling. The
dimensionless Newton coupling approaches a finite value rather than running away.

\paragraph{Weinberg's $2+\epsilon$ argument.}
Near two dimensions the fixed point can be found within perturbation theory: Newton's
coupling is nearly marginal there, so canonical and quantum scaling balance at a weakly
interacting fixed point.
Weinberg's original evidence came from the expansion around two dimensions~\cite{Weinberg:1980gg,Gastmans:1977ad,Christensen:1978sc}. In
\begin{equation}
	d=2+\epsilon,
\end{equation}
Newton's coupling has dimension
\begin{equation}
	[G]=-\epsilon.
\end{equation}
The dimensionless coupling is
\begin{equation}
	g(k)=G(k)k^\epsilon.
\end{equation}
Its beta function has the form
\begin{equation}
	\beta_g
	=
	\epsilon g
	-
	b g^2
	+
	O(g^3),
	\qquad
	b>0.
	\label{eq:two_plus_epsilon}
\end{equation}
 \begin{figure}[h]
	\centering
	\includegraphics[width=.4\textwidth]{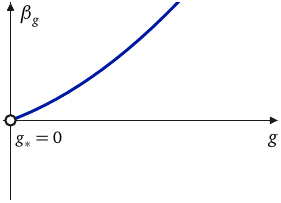}
	\includegraphics[width=.4\textwidth]{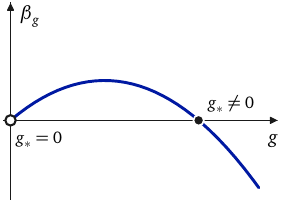}	\caption{Illustrative behaviour of beta functions: a Gaussian fixed point only (left) versus an additional non-Gaussian zero (right).}
	\label{fig:beta}
\end{figure}
Besides the Gaussian fixed point,
\begin{equation}
	g_*=0,
\end{equation}
there is a non-Gaussian fixed point,
\begin{equation}
	g_*=\frac{\epsilon}{b}+O(\epsilon^2).
\end{equation}
The derivative of the beta function at this point is
\begin{equation}
	\beta_g'(g_*)
	=
	\epsilon-2b g_*
	=
	-\epsilon+O(\epsilon^2).
\end{equation}
The critical exponent is therefore
\begin{equation}
	\theta
	=
	-\beta_g'(g_*)
	=
	\epsilon+O(\epsilon^2)>0.
\end{equation}
For small positive $\epsilon$, the interacting fixed point is UV-attractive in the Newton
direction.

This is the simplest analytic illustration of the asymptotic safety mechanism. A coupling that
is perturbatively non-renormalizable above two dimensions can nevertheless be controlled by a
non-Gaussian fixed point.

However, this is not a proof in four dimensions. Setting $\epsilon=2$ is a large extrapolation.
Moreover, the $2+\epsilon$ expansion does not by itself solve the background-independence
problem. It hints at the existence of an interacting fixed point, but it does not yet give a
complete non-perturbative and background-independent construction of quantum spacetime.

The Wilsonian criterion identifies the ultraviolet structure a viable theory should possess,
but gravity adds one more task: the coarse-graining operation itself must be formulated when
the field being averaged determines the notions of distance and momentum. The final subsection
makes this geometric step explicit and prepares the functional construction of Lecture \ref{sec:L2}.

\begin{keybox}
	\textbf{The fixed point mechanism.}
	At a non-Gaussian fixed point the anomalous dimension compensates the canonical scaling of
	Newton's coupling, $\eta_N=2-d$, so that $g$ approaches a finite value instead of growing
	without bound. Near two dimensions this happens within perturbation theory, with
	$g_*=\epsilon/b$ and $\theta=\epsilon>0$. In four dimensions the extrapolation is not
	controlled, and establishing the fixed point requires a method that does not rely on a
	small parameter.
\end{keybox}

\subsection{Coarse graining quantum geometry}

The fixed point scenario requires a concrete notion of coarse graining. For gravity this step
is itself dynamical: the metric is both the field being integrated over and the object that
defines distances, momenta, and the distinction between long- and short-wavelength modes.

\paragraph{From fields to geometry.}

In an ordinary quantum field theory one lowers a momentum scale $k$ and successively
integrates out the modes with
\begin{equation}
p^2\gtrsim k^2 .
\end{equation}
The result is an effective description of physics at resolution $k^{-1}$, and the RG flow
tells us how that description changes with the resolution. In gravity this prescription is
incomplete, because $p^2$ is defined by a metric and the metric is the fluctuating
field~\cite{Reuter:1996cp,Reuter:2012id,Reuter:2019byg}. Two things are missing at once:
\begin{enumerate}[label=\textbf{(\Alph*)},leftmargin=2em,itemsep=1pt]
	\item \emph{no scale:} there is no metric-independent notion of a scale $k$ to be lowered;
	\item \emph{no ordering principle:} there is no metric-independent way of ordering
	fluctuation modes into ``long'' and ``short'' wavelengths.
\end{enumerate}
In ordinary QFT both are supplied by the eigenvalues of the Laplacian
$\Delta_g=-g^{\mu\nu}\nabla_\mu\nabla_\nu$ of a fixed metric. A gravitational RG is therefore
more than a flow of couplings. It is a prescription for changing the resolution at which
quantum geometry is described, and it has to supply a notion of scale without making a fixed
external geometry part of the physical theory.

Approaches to quantum gravity differ in how they supply it. The continuum functional RG of
Lecture~\ref{sec:L2} introduces an auxiliary background metric and defines the cutoff through
the background Laplacian~\cite{Reuter:1996cp}. The discrete formulations discussed in
Lecture~\ref{sec:L3} identify the cutoff with a lattice spacing, a simplex size, or a
combinatorial
truncation~\cite{Hamber:2009mt,Ambjorn:2012jv,Laiho:2016nlp,Eichhorn:2018phj,Dittrich:2014ala}.
A third possibility is relational: matter reference fields, such as dust, provide a physical
frame with respect to which the gravitational degrees of freedom are described, and the flow
is formulated for these gauge-invariant
quantities~\cite{Baldazzi:2021fye,Ferrero:2024rvi,Ferrero:2025idz,Aguilar-Gutierrez:2026svf}.
Taken one step further, the dynamical geometry itself defines the modes that are coarse
grained~\cite{Becker:2020mjl,Banerjee:2023ztr,Bonanno:2026bbb}, and both missing ingredients
become physical observables: in a homogeneous cosmological model motivated by reduced loop
quantum gravity, the physical volume of the universe provides the scale~(A), and the
frequency of fluctuations measured in dust time provides their ordering~(B); the resulting
flow of the effective Hamiltonian has interacting fixed points~\cite{Ferrero:2026mak}. The
Wilsonian logic is common to all of these routes: a continuum quantum theory is obtained if
the flow reaches a fixed point with finitely many relevant directions. In this lecture we
follow the first route.

\paragraph{The spectral meaning of $k$.}

On a fixed background one decomposes fields into eigenmodes of a Laplacian,
\begin{equation}
	-\nabla^2 \varphi_n = p_n^2 \varphi_n,
\end{equation}
and coarse graining means integrating out the modes with $p_n^2\gtrsim k^2$. For gravity the
analogous construction starts from a background metric $\bar g_{\mu\nu}$, as in the background
field method~\cite{DeWitt:1967ub,Abbott:1980hw}, with Laplacian
\begin{equation}
	\Delta_{\bar g} = -\bar g^{\mu\nu}\bar\nabla_\mu\bar\nabla_\nu
\end{equation}
and eigenfunctions
\begin{equation}
	\Delta_{\bar g}\,\psi_n = \lambda_n\,\psi_n.
\end{equation}
Comparing $\lambda_n$ with $k^2$ orders the modes covariantly: eigenfunctions with
$\lambda_n\ll k^2$ vary slowly on the chosen background, those with $\lambda_n\gg k^2$ vary
rapidly. Thus $k$ labels a spectral resolution rather than a coordinate momentum, and it
acquires meaning only relative to a geometry. Lecture~\ref{sec:L3} returns to this point for
self-consistent backgrounds, where the relation between $k$ and the physical resolution is
derived~\cite{Pagani:2019vfm,Ferrero:2021xqg,Ferrero:2022hor}. How the modes are suppressed,
and how the scale-dependent functional is defined, are properties of the effective average
action; both are constructed at the beginning of Lecture~\ref{sec:L2}.

\paragraph{The role of the background.}

The background metric that defines the spectral cutoff is auxiliary. The full metric is
dynamical, schematically
\begin{equation}
	g_{\mu\nu}=\bar g_{\mu\nu}+h_{\mu\nu},
\end{equation}
and physical quantities should not depend on how it is split into $\bar g_{\mu\nu}$ and
$h_{\mu\nu}$~\cite{Litim:2002hj,Manrique:2009uh,Becker:2014qya}. This is the central tension of
continuum RG approaches to gravity:
\begin{equation}
	\begin{gathered}
		\text{we need a background to define coarse graining,}
		\\
		\text{but the background must not become physical.}
	\end{gathered}
\end{equation}

An alternative is to construct the cutoff directly from the dynamical field, by building the cutoff from the dynamical
field instead of a background. The regulator then depends on the field that is being
integrated over, and the coarse-graining step is no longer that of the ordinary Wilsonian RG:
the flow acquires additional contributions, and universal quantities are independent of the
cutoff profile only if these are kept. Bilocal flows make this structure explicit by treating
the field and the cutoff kernel as independent variables~\cite{Bonanno:2026iuc}. Building the
cutoff from the dynamical field is therefore possible, but it changes the form of the flow.

\paragraph{Summary.}
Expanded around the free theory, gravity is a predictive effective field theory at low energies,
but the Gaussian fixed point cannot be its ultraviolet completion: Newton's coupling is
irrelevant there, and infinitely many independent couplings would be needed. Wilsonian theory space allows a different possibility: a non-Gaussian fixed point
with finitely many relevant directions. Implementing that possibility requires a different notion of coarse graining, adapted to a
dynamical geometry, in which any auxiliary background must not become physical.

\bigskip

\refbox{
	asymptotic safety and the $2+\epsilon$ expansion \cite{Weinberg:1980gg,Gastmans:1977ad,Christensen:1978sc,Kawai:1989yh};
	perturbative quantum gravity \cite{tHooft:1974toh,Deser:1974cz,Goroff:1985th,vandeVen:1991gw,Stelle:1976gc};
	gravity as an effective field theory \cite{Donoghue:1994dn,Bjerrum-Bohr:2002gqz,Burgess:2003jk};
	Wilsonian renormalization \cite{Kadanoff:1966wm,Wilson:1971bg,Wilson:1973jj,Wegner:1972ih,Polchinski:1983gv};
	fixed points within perturbation theory \cite{Falls:2024noj};
	background field and background independence \cite{DeWitt:1967ub,Abbott:1980hw,Reuter:1996cp,Litim:2002hj,Manrique:2009uh,Becker:2014qya};
	field-dependent regulators \cite{Bonanno:2026iuc};
	relational formulations \cite{Baldazzi:2021fye,Ferrero:2024rvi,Ferrero:2025idz,Aguilar-Gutierrez:2026svf};
	coarse graining defined by the geometry itself \cite{Pagani:2019vfm,Becker:2020mjl,Ferrero:2021xqg,Ferrero:2022hor,Banerjee:2023ztr,Bonanno:2026bbb,Ferrero:2026mak};
	reviews of asymptotic safety \cite{Niedermaier:2006wt,Percacci:2007sz,Reuter:2012id,Eichhorn:2018yfc,Bonanno:2020bil};
	textbooks \cite{Percacci:2017fkn,Reuter:2019byg}.
}

\section{Lecture 2 --- The FRG and gravitational flows}\label{sec:L2}

The geometric coarse graining of Lecture \ref{sec:L1} is now turned into an exact functional flow. The
first  subsection develops the FRG, the effective average action, its regulator, and its theory
space interpretation. The second adapts the construction to a gauge theory of the metric,
discussing bimetric dependence, Ward identities, self-consistent backgrounds, and heat-kernel
methods. The third follows the resulting flow from the Einstein--Hilbert truncation pointing towards its generalizations.

\subsection{The effective average action and its flow}\label{sec:EAA}

A useful way to read this construction is to distinguish three objects:
\begin{center}
	\begin{tabular}{p{0.22\textwidth}p{0.67\textwidth}}
		\textbf{bare action $S$} & specifies the microscopic weight in the functional integral;\\
		\textbf{Wilsonian action $S_k$} & results from integrating out modes above a sliding scale;\\
		\textbf{effective average action $\Gamma_k$} & is a one-particle-irreducible effective action in
		which infrared modes are still suppressed.
	\end{tabular}
\end{center}

The FRG is the framework in which the scale dependence of
such functionals is described by an exact flow equation~\cite{Wetterich:1992yh,Morris:1993qb,Ellwanger:1993mw}. In these lectures we use the term FRG
 for the effective average action formulation, whose central object is $\Gamma_k$.

The Wilsonian action and the effective average action  encode coarse graining in different but
closely related ways. The former is obtained by successively integrating out high-momentum modes~\cite{Wilson:1973jj,Polchinski:1983gv},
whereas $\Gamma_k$ retains all fields in the functional integral but suppresses the infrared ones
through a scale-dependent cutoff term. This suppression gives low-momentum modes an effective
mass and postpones their contribution to the flow; it does not remove them from the theory.

The advantage of the effective average action formulation is that $\Gamma_k$ satisfies an exact flow equation with a
simple one-loop structure. As the cutoff is removed, all fluctuations are included and the
ordinary effective action is recovered,
\begin{equation}
\Gamma_{k\to0}=\Gamma.
\end{equation}
Keeping these distinctions clear prevents the common mistake of identifying the FRG cutoff with
a literal deletion of low-momentum degrees of freedom.

\paragraph{Step 1: suppress  the infrared modes.}

The effective average action turns the Wilsonian coarse graining spirit into a functional differential
equation. The regulator, the modified Legendre transform, and the exact flow equation are parts
of one construction: together they interpolate between a microscopic action and the ordinary
quantum effective action.

To introduce the construction without the additional complications of gauge symmetry and a
dynamical metric, we first consider a generic bosonic field $\varphi$ on a fixed background.
We add to the action an
infrared regulator term
\begin{equation}
	\Delta S_k[\varphi]
	=
	\frac12
	\int\frac{\dd^d q}{(2\pi)^d}\,
	\varphi(-q)\,R_k(q^2)\,\varphi(q).
	\label{eq:regulator_scalar}
\end{equation}
The cutoff kernel $R_k(q^2)$ is chosen so that
\begin{align}
	R_k(q^2) &\to 0
	&&\text{for } q^2\gg k^2,\\
	R_k(q^2) &\sim k^2
	&&\text{for } q^2\ll k^2,\\
	R_k(q^2) &\to 0
	&&\text{for } k\to0.
\end{align}
Thus low-momentum modes acquire a mass-like term and are suppressed, while high-momentum modes
are essentially unaffected.

The regulated generating functional is
\begin{equation}
	Z_k[J]
	=
	\int\mathcal D\varphi\,
	\exp\left(
	-S[\varphi]
	-\Delta S_k[\varphi]
	+
	\int J\varphi
	\right),
\end{equation}
with
\begin{equation}
	W_k[J]=\log Z_k[J],
	\qquad
	\phi=\frac{\delta W_k}{\delta J}.
\end{equation}
Here $\int J\varphi\equiv\int\dd^dx\,J(x)\,\varphi(x)$; integration over spacetime is
understood whenever the measure is omitted.
The profile may be written covariantly as
\begin{equation}
	\mathcal R_k(\Delta)=Z_k k^2\,r\!\left(\frac{\Delta}{k^2}\right),
	\label{eq:spectral_regulator_L2}
\end{equation}
where $r(z)$ is appreciable for $z\lesssim1$ and decays for $z\gg1$. In a basis of
Laplacian eigenfunctions, this statement can be read mode by mode: modes with eigenvalues much
below $k^2$ receive an additional inverse propagator of order $k^2$, modes near $k^2$ are the ones
being released as $k$ changes, and modes far above $k^2$ are essentially unaffected by the
infrared cutoff. This is the  implementation of the spectral resolution introduced at the
end of Lecture~\ref{sec:L1}.

\paragraph{Step 2: Legendre transform with the cutoff subtracted.}

The effective average action is defined by a modified Legendre transform,
\begin{equation}
	\Gamma_k[\phi]
	=
	\sup_J
	\left(
	\int J\phi - W_k[J]
	\right)
	-
	\Delta S_k[\phi].
	\label{eq:EAA}
\end{equation}
The subtraction of $\Delta S_k$ is essential. It ensures that the regulator suppresses
fluctuations in the path integral but does not remain as an artificial mass term in the
definition of the effective action.

The effective average action interpolates between two limits:
\begin{equation}
	\Gamma_k
	\longrightarrow
	S
	\qquad
	\text{for } k\to\infty,
	\qquad
	\Gamma_k
	\longrightarrow
	\Gamma
	\qquad
	\text{for } k\to0.
\end{equation}
Here $\Gamma$ denotes the usual quantum effective action, obtained after all fluctuation modes
have been integrated out. The limit $k\to0$ is therefore straightforward: the regulator
disappears and $\Gamma_k$ approaches $\Gamma$.

The ultraviolet limit requires more care. One should not think of it simply as taking a fixed
bare action and sending $k$ to infinity. In a continuum theory, the microscopic action itself
must be chosen so that the RG trajectory approaches a fixed point as the UV cutoff is removed.
The fixed point, rather than an arbitrarily prescribed bare action, defines the theory at
arbitrarily short distances. Recovering from it a bare action and a regularized functional
integral is a separate task, known as the reconstruction
problem~\cite{Manrique:2008zw,Morris:2015oca}.

Thus the above schematic interpolation is useful, but the symbol $S$ should be understood as the microscopic action associated with a
trajectory emanating from a UV fixed point.

\paragraph{Step 3: derive the flow equation.}

Differentiating the effective average action with respect to
\begin{equation}
	t=\log k
\end{equation}
gives the exact functional RG equation~\cite{Wetterich:1992yh}:
\begin{equation}
		\partial_t\Gamma_k
		=
		\frac12
		\mathrm{STr}
		\left[
		\left(
		\Gamma_k^{(2)}+R_k
		\right)^{-1}
		\partial_t R_k
		\right] .
	\label{eq:wetterich}
\end{equation}
Here
\begin{equation}
	\Gamma_k^{(2)}
	=
	\frac{\delta^2\Gamma_k}{\delta\phi\,\delta\phi}
\end{equation}
is the full inverse propagator, and $\mathrm{STr}$ denotes a supertrace over fields, indices
and momenta, with a minus sign for Grassmann fields.

This equation is the main tool of the continuum asymptotic safety program. Its importance comes
from three features.
\begin{enumerate}
\item First, it is exact. No expansion in a small coupling is used in its derivation.
\item Second, it has a one-loop form, but with the full field-dependent propagator
\begin{equation}
	\left(\Gamma_k^{(2)}+R_k\right)^{-1}.
\end{equation}
This makes the equation non-perturbative while still computationally tractable.
\item Third, it is both IR and UV finite. IR finiteness comes from the denominator: the regulator
$R_k\sim k^2$ acts as a mass for the low modes, so the propagator is bounded even for massless
fields. UV finiteness comes from the numerator: $\partial_t R_k$ falls off rapidly for
$q^2\gg k^2$, so no UV divergent momentum integrals arise. The insertion $\partial_t R_k$ is peaked around
\begin{equation}
	q^2\sim k^2,
\end{equation}
so the trace receives its dominant contribution from a momentum shell. In this sense the
Wetterich equation implements Wilson's idea of integrating out fluctuations shell by shell.
\end{enumerate}

The price is that the equation is functional and therefore impossible to solve exactly in an
interacting theory. One must approximate it.

The exact equation evolves a functional containing every operator compatible with the chosen
fields and symmetries. To extract beta functions one therefore returns to theory space and
projects the functional flow onto controlled finite- or infinite-dimensional approximations.

\paragraph{Step 4: turn the functional identity into beta functions.}

The flow equation is exact but functional: it contains infinitely many coupled structures. A
truncation is therefore not an extra physical assumption that the omitted operators vanish. It is
a projection prescription. One chooses a finite-dimensional surface in theory space, evaluates
the trace on that surface, and equates the coefficients of a selected set of operators. A reliable
calculation then asks how the answer changes when the surface, regulator, gauge, and field
parametrization are varied.

\paragraph{Truncations.}

Expanding $\Gamma_k$ in the basis of symmetry-compatible operators as in
\eqref{eq:operator_expansion} and passing to the dimensionless couplings
\eqref{eq:dimensionless_couplings}, the exact functional equation \eqref{eq:wetterich} becomes an
infinite system of coupled beta functions. This is the vector field on theory
space of Section~\ref{sec:wilson}, which can now be computed.

A truncation consists of keeping only finitely many operators,
\begin{equation}
	\Gamma_k
	\approx
	\sum_{i=1}^N  G_i(k)\,\mathcal O_i.
\end{equation}
This is the central approximation of the FRG.

There is generally no small expansion parameter that controls a truncation. Its reliability must
therefore be assessed à posteriori. One systematically enlarges the set of retained operators and
checks whether the qualitative structure of the flow and the universal quantities remain stable.
One also varies the regulator, the gauge-fixing parameters, the field parametrization, and the
treatment of background and fluctuation couplings. Results that persist under these changes are
expected to reflect properties of the underlying theory.

One should not expect all of this output to be physical. Fixed point coordinates, in particular,
are not universal, whereas critical exponents associated with essential couplings are much better
candidates. Lecture~\ref{sec:L3} makes this distinction precise; until then, it is enough to keep it in
mind when reading numbers off a flow equation.

 \begin{figure}[h]
	\centering
	\includegraphics[width=.9\textwidth]{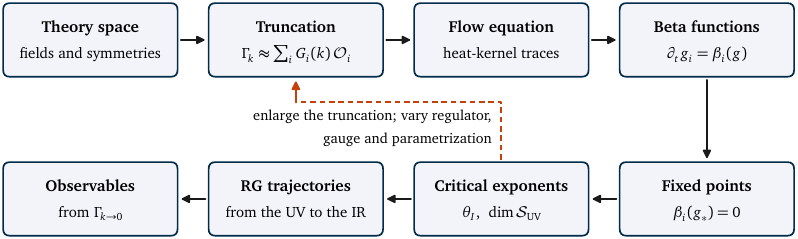}	\caption{The Asymptotic Safety program.}
	\label{fig:program}
\end{figure}

\begin{keybox}
\textbf{The asymptotic safety algorithm.}
The FRG equation is exact, but practical computations require truncations. Evidence for a
physical fixed point comes from stability under enlargement of truncations and from the
robustness of universal quantities.
\end{keybox}

\subsection{The gravitational functional RG}\label{sec:gravFRG}

In the standard formulation of the gravitational FRG~\cite{Reuter:1996cp}, on which most of
the literature is based, the calculation is organized as a sequence of  problems:
first use the background field to write a covariant gauge-fixed functional integral; then
use the same background to order fluctuation modes; finally impose identities or
self-consistency conditions that prevent the auxiliary metric from becoming observable. The
background is therefore a computational scaffold, not a physical structure selected in advance.

\begin{enumerate}[label=\textbf{Stage \arabic*:},leftmargin=2.2cm,itemsep=3pt]
\item split the full metric into a background and a fluctuation and fix the gauge of the
fluctuation;
\item add the ghost determinant and a background-covariant infrared regulator;
\item derive the  flow and the accompanying split Ward identity;
\item choose a background only after the functional identities are known, for example by imposing
a tadpole or self-consistency equation.
\end{enumerate}
This ordering matters. Setting $g=\bar g$ too early simplifies the traces but erases the
information needed to monitor split-symmetry breaking.

To apply the functional RG to gravity~\cite{Reuter:1996cp}, one introduces an auxiliary background metric and
decomposes the full metric into background and fluctuation fields,
\begin{equation}
	g_{\mu\nu}
	=
	\bar g_{\mu\nu}
	+
	h_{\mu\nu} ,
\end{equation}
as in \eqref{eq:linear_split}. The linear split is not the only option. A frequently used
alternative is the exponential parametrization
\begin{equation}
	g_{\mu\nu}=\bar g_{\mu\rho}\,\bigl(e^{h}\bigr)^{\rho}{}_{\nu},
	\qquad
	h^\rho{}_\nu=\bar g^{\rho\sigma}h_{\sigma\nu},
\end{equation}
which agrees with the linear split to first order in $h$ but differs at higher orders. The
choice of parametrization is one of the auxiliary choices on which truncated results may
depend. In the functional integral, the fluctuation $h_{\mu\nu}$ is the field that is integrated
over, while the background $\bar g_{\mu\nu}$ is held fixed and supplies the structures needed
for the gauge fixing, the differential operators, and the regulator.

This differs from standard perturbative quantum gravity. There one chooses a specific background
geometry and expands observables order by order in powers of $h_{\mu\nu}$. In the functional
renormalization group construction, by contrast, $\bar g_{\mu\nu}$ is left arbitrary and the
dependence on $h_{\mu\nu}$ is retained non-perturbatively rather than truncated to a finite-order
expansion.

The regulator is constructed from the background Laplacian,
\begin{equation}
	\Delta_{\bar g}=-\bar\nabla^2.
\end{equation}
Schematically,
\begin{equation}
	\Delta S_k
	=
	\frac12
	\int\dd^dx\,\sqrt{\bar g}\,
	h_{\mu\nu}
	R_k^{\mu\nu\rho\sigma}(\Delta_{\bar g})
	h_{\rho\sigma}.
\end{equation}
The cutoff suppresses fluctuation modes with eigenvalues
\begin{equation}
	\Delta_{\bar g}\lesssim k^2.
\end{equation}
Here the cutoff depends on the background only. When it is built instead from operators that
depend on the dynamical fields, as in proper-time or spectrally adjusted flows, the flow
equation acquires additional terms, and these must be kept for universal quantities to come out
independent of the cutoff profile~\cite{Bonanno:2026iuc}.

Gauge fixing is also defined with respect to the background metric. A common choice is
\begin{equation}
	S_{\rm gf}
	=
	\frac{1}{2\alpha}
	\int\dd^d x\,\sqrt{\bar g}\,
	\bar g^{\mu\nu}F_\mu F_\nu,
\end{equation}
with
\begin{equation}
	F_\mu
	=
	\bar\nabla^\nu h_{\mu\nu}
	-
	\frac{1+\beta}{d}\bar\nabla_\mu h.
\end{equation}
The corresponding Faddeev--Popov ghost fields must also be included.

It is useful to distinguish two transformations. Under a background diffeomorphism, the
background and fluctuation fields transform together,
\begin{equation}
	\delta_{\rm B}\bar g_{\mu\nu}=\mathcal L_v\bar g_{\mu\nu},
	\qquad
	\delta_{\rm B}h_{\mu\nu}=\mathcal L_v h_{\mu\nu},
\end{equation}
so that the full metric transforms as a tensor. Under a quantum gauge transformation, by
contrast, the background is held fixed while the fluctuation carries the transformation of the
full metric,
\begin{equation}
	\delta_{\rm Q}\bar g_{\mu\nu}=0,
	\qquad
	\delta_{\rm Q}h_{\mu\nu}=\mathcal L_v(\bar g_{\mu\nu}+h_{\mu\nu}).
\end{equation}
Gauge fixing breaks the second symmetry but can be chosen so that the first remains manifest.

The effective average action therefore depends separately on the fluctuation and background
metrics,
\begin{equation}
	\Gamma_k
	=
	\Gamma_k[h;\bar g,\text{ghosts}].
\end{equation}
This separate dependence is often referred to as a \emph{bimetric} structure~\cite{Manrique:2009uh,Becker:2014qya}. The two metrics
do not represent two independent physical geometries: $\bar g_{\mu\nu}$ is auxiliary, while
$g_{\mu\nu}=\bar g_{\mu\nu}+h_{\mu\nu}$ is the full dynamical metric.

The effective average action is invariant under background diffeomorphisms, under which
$\bar g_{\mu\nu}$ and $h_{\mu\nu}$ transform simultaneously. Nevertheless, at finite $k$ it is
not generally a functional only of the combination
$
	g_{\mu\nu}
	=
	\bar g_{\mu\nu}+h_{\mu\nu}$.

This bimetric dependence is the origin of the background independence problem in the
functional RG.

A particularly useful notion is that of a self-consistent background~\cite{Becker:2014qya,Pagani:2019vfm, Reuter:2019byg, Ferrero:2022hor}. For a given scale $k$, it
is defined by requiring that the expectation value of the fluctuation vanish,
\begin{equation}
	\langle h_{\mu\nu}\rangle_{\bar g_k^{\rm sc}}=0.
\end{equation}
Equivalently, the background satisfies the tadpole equation
\begin{equation}
	\left.
	\frac{\delta\Gamma_k[h;\bar g]}{\delta h_{\mu\nu}(x)}
	\right|_{h=0,\,\bar g=\bar g_k^{\rm sc}}
	=0.
\end{equation}
The background is then not prescribed once and for all: it is selected dynamically by the
scale-dependent quantum equations of motion.

The regulator and gauge fixing distinguish $\bar g_{\mu\nu}$ from $h_{\mu\nu}$ at finite $k$.
Consequently, the exact flow is accompanied by a modified split Ward
identity~\cite{Freire:2000bq,Litim:2002hj,Pawlowski:2005xe,Manrique:2009uh,Bridle:2013sra,Becker:2014qya,Dietz:2015owa,Labus:2016lkh}
of the schematic form
\begin{equation}
	\frac{\delta\Gamma_k}{\delta\bar g_{\mu\nu}}
	-
	\frac{\delta\Gamma_k}{\delta h_{\mu\nu}}
	=
	\mathcal I_k^{\mu\nu}[h,\bar g],
\end{equation}
where $\mathcal I_k^{\mu\nu}$ is generated by the regulator, gauge-fixing, and ghost sectors.
It vanishes when the cutoff is removed, so the usual split symmetry is recovered at $k=0$.
The flow equation must be supplemented by this identity: together, the flow and the Ward
identity determine how background dependence is controlled. In truncations, checking it becomes
a nontrivial consistency test.

Once the gravitational Hessian and regulator have been specified, the formal supertrace must be
converted into local curvature invariants. Heat-kernel techniques provide the bridge between the
spectral cutoff and beta functions for covariant operators.

\paragraph{Regulating the graviton and the ghosts.}

Both the metric fluctuations and the Faddeev--Popov ghosts $C,\bar C$ must be regulated. The
cutoff kernels are built from the background Laplacian,
\begin{equation}
	\mathcal R_k(\Delta_{\bar g})=\mathcal Z_k\,k^2\,R^{(0)}\!\left(\frac{\Delta_{\bar g}}{k^2}\right),
\end{equation}
where $R^{(0)}(z)$ is the dimensionless \emph{shape function} and $\mathcal Z_k$ contains the
appropriate wave-function renormalization (for the graviton $\mathcal Z_k\propto Z_{N,k}$, with
its tensor structure). The Wetterich equation for gravity then takes the form
\begin{equation}
	\partial_t\Gamma_k
	=
	\frac12\Tr\!\left[
	\frac{\partial_t\mathcal R_k^{\rm grav}}
	{\Gamma_k^{(2)}\big|_{hh}+\mathcal R_k^{\rm grav}}
	\right]
	-
	\Tr\!\left[
	\frac{\partial_t\mathcal R_k^{\rm gh}}
	{\Gamma_k^{(2)}\big|_{\bar CC}+\mathcal R_k^{\rm gh}}
	\right],
	\label{eq:grav_wetterich}
\end{equation}
where the minus sign and the missing factor $\tfrac12$ in the ghost term reflect the Grassmann
nature of the (complex) ghost fields.

\paragraph{How to read the gravitational trace.}

The traces in \eqref{eq:grav_wetterich} are most easily evaluated after a York
(transverse--traceless) decomposition~\cite{York:1973ia,Lauscher:2001ya, Percacci:2017fkn},
\begin{equation}
	h_{\mu\nu}=h^{\rm TT}_{\mu\nu}+\bar\nabla_\mu\xi_\nu+\bar\nabla_\nu\xi_\mu
	+\bar\nabla_\mu\bar\nabla_\nu\sigma-\tfrac1d\bar g_{\mu\nu}\bar\nabla^2\sigma
	+\tfrac1d\bar g_{\mu\nu}h ,
\end{equation}
with $\bar\nabla^\mu h^{\rm TT}_{\mu\nu}=0=\bar g^{\mu\nu}h^{\rm TT}_{\mu\nu}$ and
$\bar\nabla^\mu\xi_\mu=0$. This step is convenient but not strictly necessary. After decomposing the metric fluctuation into its tensor, vector, and scalar components, each term
in the supertrace has the schematic form
\begin{equation}
	\Tr_s\!\left[\frac{\partial_t\mathcal R_k(\Delta_s)}
	{\Gamma^{(2)}_{k,s}+\mathcal R_k(\Delta_s)}\right],
\end{equation}
where $s$ labels the spin sector. The numerator localizes the trace near the spectral shell
$\Delta_s\simeq k^2$; the denominator is the regularized inverse propagator in that sector; and
the ghost contributions enter with a minus sign in the supertrace. 

\paragraph{Heat-kernel evaluation of the traces.}

The functional RG equation involves traces over infinitely many fluctuation modes. In gravity,
these traces are built from differential operators defined by the background geometry. The
heat-kernel expansion provides a systematic way to rewrite them in terms of local curvature
invariants.

Consider a Laplace-type operator
\begin{equation}
	\Delta
	=
	-\nabla^2+\mathbf E,
\end{equation}
where $\mathbf E$ may contain curvature-dependent terms and act on scalar, vector, or tensor
fields. The associated heat kernel is
\begin{equation}
	K(s)=e^{-s\Delta},
\end{equation}
with $s$ an auxiliary parameter of dimension length squared.

For small $s$, the functional trace has the asymptotic expansion
\begin{equation}
	\Tr\,e^{-s\Delta}
	\simeq
	\frac{1}{(4\pi s)^{d/2}}
	\int\dd^d x\,\sqrt{g}\,
	\left[
	a_0+a_2s+a_4s^2+\ldots
	\right].
	\label{eq:heat_kernel_expansion}
\end{equation}
The coefficients $a_{2n}$ are local expressions constructed from the curvature and from the
operator $\Delta$. They are known as the Seeley--DeWitt coefficients~\cite{Vassilevich:2003xt,Ferrero:2023xsf}.

The first terms have a simple geometric interpretation. Schematically,
\begin{equation}
	a_0\sim 1,
	\qquad
	a_2\sim R+\mathbf E,
	\qquad
	a_4\sim
	R^2,\,
	R_{\mu\nu}R^{\mu\nu},\,
	R_{\mu\nu\rho\sigma}R^{\mu\nu\rho\sigma},
	\,\ldots
\end{equation}
Thus the expansion organizes the trace according to the number of derivatives, beginning with
the spacetime volume, followed by the Ricci scalar and then by curvature-squared terms.

More generally, the traces appearing in the RG equation have the form
\begin{equation}
	\Tr\,W(\Delta),
\end{equation}
where $W$ depends on the regularized propagator and the cutoff. To use the heat kernel for such
a function one writes $W$ as a Laplace transform,
\begin{equation}
	W(\Delta)=\int_0^\infty\dd s\,\widetilde W(s)\,e^{-s\Delta},
	\qquad\text{e.g.}\qquad
	\frac1\Delta=\int_0^\infty\dd s\,e^{-s\Delta},
\end{equation}
so that $\Tr W(\Delta)=\int_0^\infty\dd s\,\widetilde W(s)\Tr e^{-s\Delta}$, and the $s$-integrals
of the small-$s$ expansion \eqref{eq:heat_kernel_expansion} produce the functionals
\begin{equation}
	Q_n[W]=\frac{1}{\Gamma(n)}\int_0^\infty\dd z\,z^{n-1}W(z),\qquad n>0 .
\end{equation}
The heat-kernel expansion then
takes the schematic form
\begin{equation}
	\Tr\,W(\Delta)
	=
	\frac{1}{(4\pi)^{d/2}}
	\int\dd^d x\,\sqrt{g}\,
	\left[
	c_0[W]\,a_0
	+
	c_2[W]\,a_2
	+
	c_4[W]\,a_4
	+
	\ldots
	\right].
\end{equation}
with $c_{2n}[W]=Q_{d/2-n}[W]$. The coefficients $c_{2n}[W]$ contain the dependence on the regulator and the propagator,
whereas the coefficients $a_{2n}$ contain the local geometric information.

For gravity, the metric fluctuations are decomposed into tensor, vector, scalar, and ghost
sectors. Each sector contributes its own Laplace-type operator, and the corresponding
heat-kernel expansions are combined in the supertrace.

\begin{keybox}
\textbf{Heat-kernel method.}
The heat kernel turns traces over fluctuation modes into a local expansion in curvature
invariants. It is therefore the standard bridge between the spectral form of coarse graining
and the geometric terms appearing in the effective action.
\end{keybox}

\subsection{The Einstein--Hilbert flow and its extensions}

The Einstein--Hilbert truncation  is the smallest projection that can answer the first nontrivial question: can the
canonical growth of Newton's coupling be balanced by anomalous scaling? The calculation follows a
 recipe:
\begin{enumerate}[label=\textbf{\arabic*.},leftmargin=1.8em,itemsep=2pt]
\item choose the truncation and a background on which its operators are distinguishable;
\item compute the Hessian, add gauge fixing, ghosts, and the cutoff;
\item evaluate the traces, usually through a heat-kernel expansion;
\item match the coefficients of $\int\sqrt{\bar g}$ and $\int\sqrt{\bar g}\,\bar R$;
\item convert to dimensionless couplings and solve $\beta_g=\beta_\lambda=0$;
\item linearize the flow and then repeat the calculation under controlled variations.
\end{enumerate}

The first quantitative test retains the two operators already present in the classical action.
The Einstein–Hilbert truncation already exhibits the Reuter fixed point and provides a reference for higher-order truncations.

The simplest approximation to the gravitational effective average action retains only the two
operators already present in the Einstein--Hilbert action:
\begin{equation}
	\Gamma_k[g]
	=
	\frac{1}{16\pi G_k}
	\int\dd^d x\,\sqrt{g}\,
	\left(
	2\Lambda_k-R
	\right)
	+
	S_{\rm gf}
	+
	S_{\rm gh}.
	\label{eq:EH_truncation}
\end{equation}
Here $G_k$ and $\Lambda_k$ are the scale-dependent Newton coupling and cosmological constant,
while $S_{\rm gf}$ and $S_{\rm gh}$ denote the gauge-fixing and ghost actions. This ansatz has
the same form as the classical Einstein--Hilbert action, but its couplings evolve with the
coarse-graining scale $k$ as quantum fluctuations are integrated out.
The corresponding dimensionless couplings are
\begin{equation}
	g_k=G_k k^{d-2},
	\qquad
	\lambda_k=\Lambda_k k^{-2}.
\end{equation}

To compute the beta functions, one expands the action to second order in the fluctuation field.
The resulting Hessian $\Gamma_k^{(2)}$ defines differential operators acting on the metric
fluctuation and ghost sector.

On a general background, these operators contain both Laplacian terms and explicit curvature
dependence. Heat-kernel methods can nevertheless be used to expand the functional traces in a
basis of local curvature invariants. Retaining the terms proportional to
\begin{equation}
	\int\dd^d x\,\sqrt{g},
	\qquad
	\int\dd^d x\,\sqrt{g}\,R,
\end{equation}
then determines the running of the cosmological constant and Newton's coupling.

The beta functions take the schematic form
\begin{align}
	\partial_t g_k
	&=
	\left(d-2+\eta_N\right)g_k,
	\label{eq:beta_g_EH}
	\\
	\partial_t\lambda_k
	&=
	-\left(2-\eta_N\right)\lambda_k
	+
	g_k\,L_1(\lambda_k)
	+
	g_k\,\eta_N\,L_2(\lambda_k),
	\label{eq:beta_lambda_EH}
\end{align}
where
\begin{equation}
	\eta_N
	=
	-\partial_t\ln Z_N
\end{equation}
is the anomalous dimension associated with Newton's coupling. In many implementations it can
be written as
\begin{equation}
	\eta_N
	=
	\frac{g_k B_1(\lambda_k)}
	{1-g_k B_2(\lambda_k)}.
\end{equation}
The functions $L_i$ and $B_i$ encode the contributions of the regularized fluctuation and ghost
modes \cite{Reuter:2012id, Reuter:2019byg}. Their precise form depends on the regulator, gauge fixing, and field decomposition.

The flow exhibits two qualitatively distinct fixed points. The first is the Gaussian fixed point,
\begin{equation}
	g_*=0,
	\qquad
	\lambda_*=0.
\end{equation}
Near this point the scaling is governed primarily by the canonical dimensions. As discussed in
Lecture~1, it does not provide a predictive ultraviolet completion of gravity in four dimensions.

The second is an interacting, non-Gaussian fixed point,
\begin{equation}
	g_*\neq0,
	\qquad
	\lambda_*\neq0,
\end{equation}
commonly called the Reuter fixed point~\cite{Reuter:1996cp,Souma:1999at,Lauscher:2001ya,Reuter:2001ag,Litim:2003vp}. It realizes the mechanism anticipated in
Section~\ref{sec:AS}: since $g_*\neq0$, the condition $\beta_g=0$ forces
$\eta_N(g_*,\lambda_*)=2-d$, that is $\eta_N=-2$ in four dimensions. The explicit calculation thus yields the fixed point anticipated in Section 1.3.

In the Einstein--Hilbert truncation, the two critical exponents often form a complex-conjugate
pair,
\begin{equation}
	\theta_{1,2}
	=
	\theta'\pm i\theta'',
	\qquad
	\theta'>0.
\end{equation}
The positive real part implies that both eigendirections are UV-attractive, while the imaginary
part produces a spiralling approach to the fixed point. Hence
\begin{equation}
	\dim\mathcal S_{\rm UV}=2 ,
\end{equation}
and the Einstein--Hilbert truncation provides a realization of asymptotic safety with two free
parameters, which may be traded for the observed values of Newton's constant and the
cosmological constant.

\begin{figure}[h]
	\centering
	\includegraphics[width=.75\textwidth]{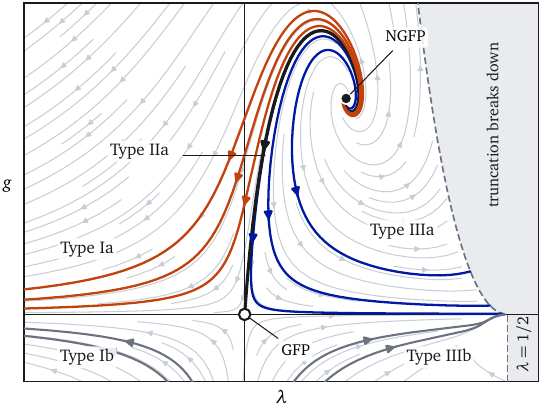}
	\caption{RG flow of the Einstein--Hilbert truncation in the $(\lambda,g)$-plane, with arrows
	pointing towards the IR. The trajectories spiral out of the non-Gaussian Reuter fixed point (NGFP)
	at positive $g_*,\lambda_*$; the Gaussian fixed point (GFP) sits at the origin. The exact values of the fixed point depend on computational details. The trajectories are
	classified according to their IR behaviour~\cite{Reuter:2001ag}: Type~Ia ($\lambda_{k\to0}<0$), Type~IIa (the
	separatrix, $\lambda_{k\to0}=0$), and Type~IIIa ($\lambda_{k\to0}>0$); Types~Ib and IIIb have $g<0$. Type~IIIa trajectories run into the boundary
	$\lambda=1/2$, where the truncation breaks down. Here the regularized propagator, proportional to
	$1/(1-2\lambda)$, becomes singular, see question~(c)
	in \hyperref[sec:partC]{Part~C} of the tutorial.}
	\label{fig:EH_flow}
\end{figure}

The Einstein--Hilbert truncation contains only two couplings. To see whether the fixed point
is more than an artefact of this approximation, one has to include further operators and
check that the fixed point and its critical exponents remain.

\paragraph{Higher derivatives, matter, and Lorentzian signature.}

The Einstein--Hilbert truncation is only the first approximation. To test whether the fixed
point is physical, one must enlarge the truncation.

A natural extension is the $f(R)$ truncation~\cite{Codello:2007bd,Machado:2007ea,Codello:2008vh},
\begin{equation}
	\Gamma_k[g]
	=
	\int\dd^dx\,\sqrt{g}\,f_k(R),
\end{equation}
with
\begin{equation}
	f_k(R)
	=
	\sum_{n=0}^N a_n(k)R^n.
\end{equation}
 These truncations include increasingly many powers of the scalar curvature, and have been pushed
to polynomial orders of several tens~\cite{Falls:2013bv,Falls:2014tra}. As the order $N$
is increased, the non-Gaussian fixed point generally persists, and the number of relevant
directions appears to remain finite and small, typically of order two or three in polynomial
$f(R)$ studies.

More general truncations~\cite{Benedetti:2009rx,Gies:2016con} include operators such as
\begin{equation}
	R_{\mu\nu}R^{\mu\nu},
	\qquad
	R_{\mu\nu\rho\sigma}R^{\mu\nu\rho\sigma},
	\qquad
	C_{\mu\nu\rho\sigma}C^{\mu\nu\rho\sigma},
	\qquad
	R\Delta R,
	\qquad
	R^3,
	\qquad
	\ldots
\end{equation}

Several qualitative features are repeatedly observed:
\begin{itemize}
	\item the non-Gaussian fixed point persists;
	\item the number of relevant directions remains finite and small;
\item fixed point coordinates vary with the regulator, gauge, parametrization, and truncation;
\item critical exponents, which govern the scaling of perturbations around the fixed point,
are typically more stable under these changes.
\end{itemize}

A realistic quantum gravity theory must accommodate also matter. In the FRG framework, one adds scalar,
fermion and gauge fields to the gravitational effective average action:
\begin{equation}
	\Gamma_k
	=
	\Gamma_k^{\rm grav}
	+
	\Gamma_k^{\rm matter}
	+
	\Gamma_k^{\rm int}.
\end{equation}
The gravitational fixed point can then be studied together with matter beta functions.

Two questions arise once matter is included: whether the gravitational fixed point persists,
and whether it constrains the matter couplings. Current evidence supports the first for the
matter content of the Standard Model~\cite{Dona:2013qba,Meibohm:2015twa}, and the second is
the route towards
phenomenology (see \cite{Shaposhnikov:2009pv,Eichhorn:2017ylw,Pastor-Gutierrez:2022nki} as illustrations). We refer
to the reviews~\cite{Eichhorn:2018yfc,Eichhorn:2022gku,Eichhorn:2026uqj} for the present
status.

Finally, all flows discussed so far are Euclidean. For gravity the continuation to real time
is not the Wick rotation of a field theory on a fixed background, because the metric that
would be rotated is itself dynamical~\cite{Baldazzi:2018mtl}, and unitarity and causality
have to be addressed directly in Lorentzian signature~\cite{Platania:2020knd}. Flows have
been formulated on foliated
spacetimes~\cite{Manrique:2011jc,Rechenberger:2012dt,Biemans:2016rvp,Saueressig:2023tfy,Korver:2024sam,Wang:2026pgo},
through the spectral representation of the graviton
propagator~\cite{Bonanno:2021squ,Fehre:2021eob}, covariantly on Lorentzian
backgrounds~\cite{DAngelo:2022vsh,DAngelo:2023tis,DAngelo:2023wje,DAngelo:2025yoy}, and
relationally~\cite{Thiemann:2024vjx,Ferrero:2024rvi, Ferrero:2025idz,Ferrero:2026mak}. A non-Gaussian fixed point is found in
these settings as well.

\paragraph{Summary.}
The scale dependence of the effective average action is governed by an exact flow equation of one-loop form.  In the standard formulation for gravity, its evaluation requires the
background field method, ghosts, split Ward identities, and heat-kernel methods. Across
Einstein--Hilbert, higher-curvature and gravity--matter truncations, and in Lorentzian
signature, the recurring result is a non-Gaussian fixed point with a finite set of relevant
directions. The remaining question is which parts of this evidence are universal and
physical.

\bigskip

\refbox{
	flow equation \cite{Wetterich:1992yh,Morris:1993qb,Ellwanger:1993mw,Reuter:1993kw};
	reviews of the FRG \cite{Berges:2000ew,Pawlowski:2005xe,Dupuis:2020fhh};
	reconstruction problem \cite{Manrique:2008zw,Morris:2015oca};
	gravitational flow and the Einstein--Hilbert truncation
	\cite{Reuter:1996cp,Souma:1999at,Lauscher:2001ya,Reuter:2001ag,Litim:2003vp,Codello:2008vh};
	background dependence and split Ward identities
	\cite{Freire:2000bq,Litim:2002hj,Manrique:2009uh,Bridle:2013sra,Becker:2014qya,Dietz:2015owa,Labus:2016lkh};
	higher-derivative truncations
	\cite{Codello:2007bd,Machado:2007ea,Benedetti:2009rx,Falls:2013bv,Falls:2014tra,Gies:2016con};
	fluctuation approach \cite{Christiansen:2015rva,Denz:2016qks,Pawlowski:2020qer};
	other field variables \cite{Harst:2012ni,Eichhorn:2013xr};
	gravity--matter systems
	\cite{Dona:2013qba,Meibohm:2015twa,Shaposhnikov:2009pv,Eichhorn:2017ylw,Pastor-Gutierrez:2022nki,Eichhorn:2018yfc,Eichhorn:2022gku,Eichhorn:2026uqj};
	Lorentzian signature
	\cite{Manrique:2011jc,Biemans:2016rvp,Bonanno:2021squ,Fehre:2021eob,DAngelo:2023wje,DAngelo:2025yoy,Ferrero:2024rvi};
	path-integral measure \cite{Bonanno:2025xdg};
	heat-kernel methods and the trace anomaly \cite{Vassilevich:2003xt,Ferrero:2023xsf,Ferrero:2023unz};
	regulator dependence and universality \cite{Bonanno:2026iuc};
	reviews and textbooks \cite{Saueressig:2023irs,Percacci:2017fkn,Reuter:2019byg}.
}

\section{Lecture 3 --- Physical content of the quantum gravity fixed point}\label{sec:L3}

A fixed point is not yet a physical prediction. We first identify which parts of an RG flow
survive changes of parametrization and field variables. This leads to the essential
renormalization group and to a finite set of physical parameters. We then ask how physical
observables are localized in a diffeomorphism-invariant theory. In the second part of the
lecture the effective action is put on shell: the tadpole equation selects a scale-dependent
mean spacetime, and spectral probes reveal how the resolving power of the theory changes
along the RG trajectory. This gives a background-independent reassessment of the usual
vacuum energy argument for the cosmological constant. Finally, continuum and discrete
approaches are compared at the level where such a comparison is meaningful: their continuum
limits and universal data.

\subsection{Which RG data are physical?}\label{sec:physical_data}

The calculations of Lecture \ref{sec:L2} produce beta functions, fixed point coordinates, and critical
exponents. These quantities do not all have the same status. Couplings are coordinates on theory
space, and an off-shell effective action also contains information about the normalization and
parametrization of the fields. Before interpreting a fixed point, we must separate coordinate data
from invariant data and essential parameters from redundant ones.

\paragraph{Coordinates on theory space.}

Write the effective average action as
\begin{equation}
    \Gamma_k[\Phi]
    =
    \sum_i g_i(k)\,\mathcal O_i[\Phi].
\end{equation}
The numbers $g_i$ depend on the chosen basis of operators. Under an invertible change of
coordinates,
\begin{equation}
    g_i\longrightarrow g'_a=f_a(g),
\end{equation}
the beta functions transform as a vector field,
\begin{equation}
    \beta'_a(g')
    =
    \frac{\partial f_a}{\partial g_i}\,\beta_i(g).
\end{equation}
Consequently, the numerical position of a fixed point changes,
\begin{equation}
    g'_{a*}=f_a(g_*),
\end{equation}
while the stability matrices are related by a similarity transformation,
\begin{equation}
    B'=JBJ^{-1},
    \qquad
    J_{ai}=\left.\frac{\partial f_a}{\partial g_i}\right|_{g_*}.
\end{equation}
Their eigenvalues, and hence the critical exponents, are invariant under regular coordinate
changes. This is why fixed point coordinates are useful diagnostics but are not themselves
observables \cite{Wegner:1974sla,Falls:2025sxu}.

At finite truncation order, regulator, gauge, and parametrization changes are not equivalent to
exact coordinate transformations. Residual variations therefore remain,
\begin{equation}
    g_{i*}=g_{i*}(s),
    \qquad
    \theta_I=\theta_I(s),
\end{equation}
where $s$ denotes collectively the auxiliary choices. Stability under improvements of the
truncation and under variations of $s$ is evidence that the calculation is approaching universal
information.

\paragraph{The essential renormalization group and on-shell physics.}

Let us now sharpen the distinction between physical and unphysical running.

The effective average action is an off-shell object. It is defined for arbitrary field
configurations and therefore contains more information than is needed to describe observables.
Part of its scale dependence may simply reflect a change of field variables along the RG
trajectory.

To see this, consider an infinitesimal field redefinition,
\begin{equation}
	\Phi^A
	\longrightarrow
	\Phi^A+\epsilon F^A[\Phi].
\end{equation}
The effective action changes according to
\begin{equation}
	\delta\Gamma_k
	=
	\epsilon
	\int\dd^d x\,
	F^A[\Phi]
	\frac{\delta\Gamma_k}{\delta\Phi^A}.
	\label{eq:L3_field_redefinition}
\end{equation}
The important point is that the right-hand side is proportional to the effective equations of
motion,
\begin{equation}
	\frac{\delta\Gamma_k}{\delta\Phi^A}=0.
	\label{eq:L3_effective_eom}
\end{equation}
Hence,
\begin{equation}
	\delta\Gamma_k\big|_{\rm on\ shell}=0.
\end{equation}

Two effective actions that differ by a term of the form
\begin{equation}
	\mathcal O_{\rm red}
	=
	\int\dd^d x\,
	F^A[\Phi]
	\frac{\delta\Gamma_k}{\delta\Phi^A}
\end{equation}
have different off-shell representations, but the same on-shell content. Such operators are
called redundant, and the couplings multiplying them are \emph{inessential} in the sense of
Wegner~\cite{Wegner:1974sla}. Their couplings describe a choice of field coordinates rather than an
independent physical interaction.

This gives a useful interpretation of the RG flow. Schematically, it may be decomposed as
\begin{equation}
	\partial_t\Gamma_k
	=
	\left(\partial_t\Gamma_k\right)_{\rm ess}
	+
	\int\dd^d x\,
	\Psi_k^A[\Phi]
	\frac{\delta\Gamma_k}{\delta\Phi^A}.
	\label{eq:L3_flow_decomposition}
\end{equation}
The first term changes the physical theory. The second term changes the parametrization used to
describe it and vanishes once the effective equations of motion are imposed.

The essential renormalization group~\cite{Baldazzi:2021ydj} makes this separation part of the flow equation itself,
\begin{equation}
	\partial_t\Gamma_k
	+
	\int\dd^d x\,
	\Psi_k^A[\Phi]
	\frac{\delta\Gamma_k}{\delta\Phi^A}
	=
	\frac12\STr
	\left[
	\left(\Gamma_k^{(2)}+\mathcal R_k\right)^{-1}
	\partial_t\mathcal R_k
	\right].
	\label{eq:L3_essential_FRG}
\end{equation}
The kernel $\Psi_k^A$ describes a scale-dependent field redefinition. It can be chosen so that
selected inessential couplings remain fixed along the trajectory.

A familiar example is the wave-function normalization of a scalar field,
\begin{equation}
	\Gamma_k[\phi]
	=
	\int\dd^d x
	\left[
	\frac{Z_k}{2}(\partial\phi)^2
	+V_k(\phi)
	\right].
\end{equation}
By introducing the renormalized field
\begin{equation}
	\phi_R=Z_k^{1/2}\phi,
\end{equation}
one may impose
\begin{equation}
	Z_k=1
\end{equation}
at all scales. The information contained in the running of $Z_k$ is then transferred to the
scale dependence of the field,
\begin{equation}
	\partial_t\phi_R
	=
	-\frac{\eta}{2}\phi_R,
	\qquad
	\eta=-\partial_t\ln Z_k.
\end{equation}
Nothing physical has been lost. We have  selected a convenient coordinate system on theory
space.

The same idea has a particularly direct application in
gravity~\cite{Baldazzi:2021orb,Kawai:2023rgy,Baldazzi:2023pep}. Consider the Einstein--Hilbert
effective action,
\begin{equation}
	\Gamma_k[g]
	=
	\frac{1}{16\pi G_k}
	\int\dd^d x\,\sqrt g\,
	\left(-R+2\Lambda_k\right).
	\label{eq:L3_EH_essential}
\end{equation}
Under a constant rescaling of the metric, $g_{\mu\nu}\to\omega g_{\mu\nu}$, we have
$\sqrt g\to\omega^{d/2}\sqrt g$ and $R\to\omega^{-1}R$, so the rescaling can be absorbed into
the couplings,
\begin{equation}
	G_k
	\longrightarrow
	G_k\,\omega^{1-d/2},
	\qquad
	\Lambda_k
	\longrightarrow
	\omega\Lambda_k.
	\label{eq:L3_G_Lambda_rescaling}
\end{equation}
The separate values of $G_k$ and $\Lambda_k$ therefore depend on the normalization chosen for
the metric. Only the combination
\begin{equation}
	\tau_k
	=
	G_k\Lambda_k^{(d-2)/2}
	\label{eq:L3_tau_essential}
\end{equation}
is invariant, which in four dimensions is $\tau_k=G_k\Lambda_k$. The two couplings of the
off-shell action thus do not represent two independent physical parameters: one combination
is absorbed into the normalization of the metric, and $\tau_k$ carries the essential
information.

The same conclusion follows on shell. The solutions of the effective Einstein equation are
Einstein spaces,
\begin{equation}
	R_{\mu\nu}
	=
	\frac{2}{d-2}\Lambda_k g_{\mu\nu},
	\label{eq:L3_Einstein_space}
\end{equation}
whose curvature radius is set by the cosmological constant, $L_k^{-2}\propto\Lambda_k$. A
rescaling of the metric changes the numerical value of $L_k$, but not the ratio
\begin{equation}
	\frac{G_k}{L_k^{d-2}}
	\propto
	\tau_k ,
\end{equation}
which compares the gravitational interaction scale with the curvature scale of the on-shell
geometry.

Since the powers of $k$ cancel, $\tau_k$ has the same form in terms of the dimensionless
couplings $g_k=k^{d-2}G_k$ and $\lambda_k=\Lambda_k/k^2$,
\begin{equation}
	\tau_k
	=
	g_k\lambda_k^{(d-2)/2},
	\qquad
	\partial_t\tau_k
	=
	\tau_k
	\left[
	\frac{\beta_g}{g_k}
	+
	\frac{d-2}{2}
	\frac{\beta_\lambda}{\lambda_k}
	\right].
	\label{eq:L3_beta_tau}
\end{equation}
The physical fixed point condition is formulated in the essential sector,
$\beta_\tau(\tau_*)=0$, and the number of free parameters is the number of relevant
directions that remain after the redundant field-redefinition directions have been removed.

\paragraph{From fixed points to observables: the localization problem.}

Even an essential fixed point is not yet an observable. In ordinary QFT, a local field insertion
\begin{equation}
    \mathcal O(x)
\end{equation}
is interpreted as a measurement at the spacetime point with coordinates $x$. In gravity this
interpretation fails because $x$ is not a physical label. A diffeomorphism changes the coordinate
assigned to the same event. The difficulty is therefore not only to construct a gauge-invariant
field combination; one must also specify invariantly where and when it is measured.

As an illustration, consider a scalar $\phi$. The quantity
\begin{equation}
    \phi(x_0)
\end{equation}
is a scalar under a passive coordinate transformation only if the argument is transformed as well.
Keeping the numerical coordinate $x_0$ fixed selects a different physical event after a
diffeomorphism. Thus a coordinate-localized correlator
\begin{equation}
    \langle\phi(x)\phi(y)\rangle
\end{equation}
does not yet specify a diffeomorphism-invariant measurement protocol.

The relational resolution is to use dynamical fields as a physical reference frame~\cite{Rovelli:2001bz,Dittrich:2005kc,Giddings:2005id}. This idea was
originally developed in the Hamiltonian treatment of generally covariant systems, where one seeks
to construct observables for a constrained gravitational theory by referring one dynamical degree
of freedom to another~\cite{Bergmann:1961wa,Rovelli:1990ph}. In the present setting a set of scalar fields can play the role of physical
clocks and rods~\cite{Brown:1994py,Giesel:2012rb}. Let
\begin{equation}
    X^A(x),
    \qquad A=0,\ldots,d-1,
\end{equation}
be scalar clock and rod fields, with a locally invertible map
\begin{equation}
    x^\mu\longmapsto X^A(x),
    \qquad
    \det\left(\frac{\partial X^A}{\partial x^\mu}\right)\neq0.
\end{equation}
Instead of asking for the value of $\phi$ at $x_0$, we ask for its value at the event where the
physical readings are $X^A=X_0^A$,
\begin{equation}
    \phi_{\rm rel}(X_0)
    =
    \left.\phi(x)\right|_{X^A(x)=X_0^A}.
    \label{eq:relational_scalar}
\end{equation}
Both $\phi$ and $X^A$ are moved by a diffeomorphism, but their relation is unchanged.

An integral representation makes the localization explicit,
\begin{equation}
    \phi_{\rm rel}(X_0)
    =
    \int\dd^d x\,
    \phi(x)
    \delta^{(d)}\!\left(X(x)-X_0\right)
    \left|
    \det\left(\frac{\partial X^A}{\partial x^\mu}\right)
    \right|.
    \label{eq:relational_delta}
\end{equation}
The delta function identifies the event, while the Jacobian converts the coordinate integral into
an integral over physical readings. The reference fields are not a passive coordinate convention:
they represent the clocks and rods entering the measurement.

The corresponding relational two-point function is
\begin{equation}
    G_{\rm rel}(X,Y)
    =
    \left\langle
        \phi_{\rm rel}(X)\phi_{\rm rel}(Y)
    \right\rangle.
    \label{eq:relational_two_point}
\end{equation}
It correlates two events selected by physical reference data. In the canonical language~\cite{Ferrero:2025efd}, choosing such a frame deparametrizes the constrained system: one reference field plays
the role of a clock, the remaining ones label spatial positions, and the path integral can be
constructed directly for the physical degrees of freedom.

The construction is frame dependent but not gauge arbitrary. Different physical clocks correspond
to different experimental questions. In an idealized regime two good reference frames should be
related by a change of observer, whereas a gauge transformation merely changes the mathematical
description of the same frame. This distinction is important when interpreting a relational RG~\cite{Aguilar-Gutierrez:2026svf}:
the flow may be formulated for observables associated with a chosen physical frame, and comparing
different frames becomes part of the physics rather than a gauge-fixing exercise.

The logical endpoint of this subsection is therefore
\begin{equation}
    \text{essential fixed point}
    \longrightarrow
    \text{essential trajectory}
    \longrightarrow
    \Gamma_{k\to0}
    \longrightarrow
    G_{\rm rel}(X,Y).
\end{equation}
The fixed point controls the ultraviolet boundary condition.

\begin{keybox}
\textbf{Essential RG and observables.}
The effective average action is an off-shell object, and part of its running may describe only
a change of field variables. Redundant operators are proportional to the effective equations of
motion and vanish on shell. The essential RG removes these directions and isolates the running
that can affect physical solutions and observables. Relational observables then replace
coordinate localization by physical clocks and rods.
\end{keybox}

\subsection{Probing cosmological spacetime}\label{sec:cosmological_probe}

The previous subsection identified the physical information carried by the RG flow. We now ask how
this information appears geometrically. The effective average action is an off-shell functional of
a mean metric and a background metric. To describe the vacuum geometry selected by the theory, it
must be evaluated on a self-consistent spacetime.

\paragraph{Self-consistent backgrounds.}

With a linear split
   $g_{\mu\nu}=\bar g_{\mu\nu}+h_{\mu\nu}$,
the expectation value of the full metric is
\begin{equation}
    \langle\widehat g_{\mu\nu}\rangle_{\bar g}
    =
    \bar g_{\mu\nu}
    +
    \langle\widehat h_{\mu\nu}\rangle_{\bar g}.
\end{equation}
A self-consistent background~\cite{Pagani:2019vfm,Ferrero:2022hor} is defined by
\begin{equation}
    \langle\widehat h_{\mu\nu}\rangle_{\bar g=\bar g_k^{\rm sc}}=0,
    \qquad
    \langle\widehat g_{\mu\nu}\rangle
    =
    \bar g_{k\,\mu\nu}^{\rm sc}.
\end{equation}
At vanishing sources this is equivalent to the tadpole equation
\begin{equation}
    \left.
    \frac{\delta\Gamma_k[h;\bar g]}
         {\delta h_{\mu\nu}(x)}
    \right|_{h=0,\,\bar g=\bar g_k^{\rm sc}}
    =0.
    \label{eq:L3_tadpole}
\end{equation}
Thus the background is not chosen by hand. It is selected dynamically by the effective field
equation, and because $\Gamma_k$ runs, the solution $\bar g_k^{\rm sc}$ runs as well.

In the Einstein--Hilbert approximation, \eqref{eq:L3_tadpole} becomes
\begin{equation}
    R_{\mu\nu}(\bar g_k^{\rm sc})
    -\frac12R(\bar g_k^{\rm sc})\bar g_{k\,\mu\nu}^{\rm sc}
    +\Lambda_k\bar g_{k\,\mu\nu}^{\rm sc}
    =0.
\end{equation}
Taking the trace gives
\begin{equation}
    R(\bar g_k^{\rm sc})
    =
    \frac{2d}{d-2}\Lambda_k,
\end{equation}
and therefore
\begin{equation}
    R_{\mu\nu}(\bar g_k^{\rm sc})
    =
    \frac{2}{d-2}\Lambda_k\bar g_{k\,\mu\nu}^{\rm sc}.
    \label{eq:running_Einstein_metric}
\end{equation}
If $\mathring g_{\mu\nu}$ solves the same equation with $\mathring\Lambda$, then
\begin{equation}
    \bar g_{k\,\mu\nu}^{\rm sc}
    =
    \frac{\mathring\Lambda}{\Lambda_k}\,
    \mathring g_{\mu\nu}.
    \label{eq:metric_rescaling_Lambda}
\end{equation}
Hence every proper length scales as
\begin{equation}
    L_k
    =
    \sqrt{\frac{\mathring\Lambda}{\Lambda_k}}\,L_{\mathring g}
    \propto
    \Lambda_k^{-1/2}.
\end{equation}
Near the non-Gaussian fixed point,
\begin{equation}
    \Lambda_k=\lambda_*k^2,
\end{equation}
so that
\begin{equation}
    L_k\propto k^{-1}.
\end{equation}
The ultraviolet fixed point therefore generates a self-similar family of mean spacetimes~\cite{Ferrero:2021xqg,Ferrero:2022dpk}.

\paragraph{Running geometry and the spectral probe.}

As discussed in Lecture \ref{sec:L1}, coarse graining should be defined spectrally. At a fixed background, the Laplacian satisfies
\begin{equation}
    -\Box_{\bar g}\chi_n=E_n[\bar g]\chi_n,
\end{equation}
and the regulator separates modes according to whether $E_n$ is smaller or larger than $k^2$.
On shell, however, the metric itself depends on $k$. The relevant spectral problem is therefore
\begin{equation}
    -\Box_{\bar g_k^{\rm sc}}\chi_n(x;k)
    =
    E_n(k)\chi_n(x;k).
    \label{eq:spectral_flow_L3}
\end{equation}
The family $k\mapsto\{E_n(k),\chi_n(k)\}$ is a spectral flow. It contains the indirect scale
dependence arising from the continual readjustment of the geometry.

A useful probe is the cutoff mode, defined by
\begin{equation}
    E_{n_{\rm COM}(k)}(k)=k^2.
    \label{eq:COM_condition}
\end{equation}
It lies at the boundary between modes already integrated out and modes still suppressed by the
cutoff. Its spatial variation gives an operational estimate of the resolving power associated with
$\Gamma_k$.

For a four-sphere of radius $L_k$ \cite{Pagani:2019vfm}, the large-$n$ eigenvalues behave as
\begin{equation}
    E_n(k)\simeq\frac{n^2}{L_k^2}.
\end{equation}
Equation~\eqref{eq:COM_condition} then gives
\begin{equation}
    n_{\rm COM}(k)
    \simeq
    kL_k
    \simeq
    \frac{k}{\sqrt{\Lambda_k}}.
    \label{eq:nCOM}
\end{equation}
In a classical regime where $\Lambda_k\simeq\Lambda_0$, one finds
\begin{equation}
    n_{\rm COM}(k)\propto k,
\end{equation}
so increasing $k$ improves the angular resolution, as on a rigid background. At the fixed point,
however,
\begin{equation}
    \Lambda_k\simeq\lambda_*k^2
    \quad\Longrightarrow\quad
    n_{\rm COM}(k)\longrightarrow\frac1{\sqrt{\lambda_*}}.
\end{equation}
The resolving power saturates. Large RG scale does not imply arbitrarily short resolvable proper
length once the backreaction of the geometry is included.

\begin{figure}[h]
	\centering
	\includegraphics[width=.75\textwidth]{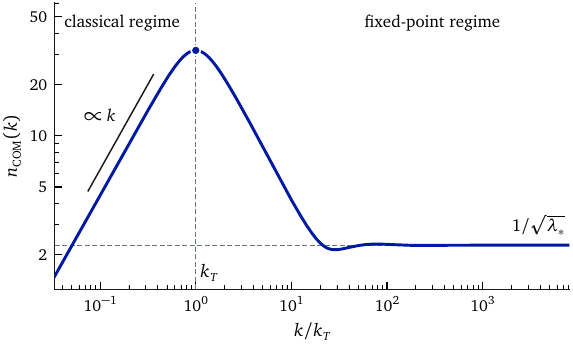}\\
	\includegraphics[width=.75\textwidth]{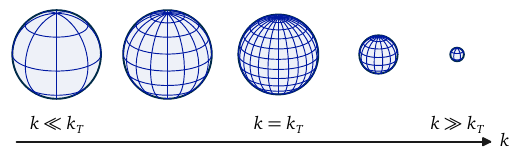}
	\caption{Top: the cutoff-mode number $n_{\rm COM}(k)$ along a Type~IIIa trajectory in a
	background-independent theory. It grows linearly in the classical regime, is maximal at the
	turning scale $k_T$, and saturates in the fixed point regime. Bottom: the corresponding
	self-consistent spheres. For increasing $k$ the resolution of the cutoff modes
	becomes finer until $k_T$, but beyond it the sphere shrinks faster than the probe refines.}
	\label{fig:nCOM}
\end{figure}

A simple model trajectory interpolating between the two regimes is
\begin{equation}
	\Lambda_k=\Lambda_0\sqrt{1+\ell^4k^4},
\end{equation}
with $\ell$ a length scale: for $k\ll\ell^{-1}$ one has $\Lambda_k\simeq\Lambda_0$ (classical
regime, $n_{\rm COM}\propto k$), while for $k\gg\ell^{-1}$ one has $\Lambda_k\simeq\lambda_*k^2$
with $\lambda_*=\Lambda_0\ell^2$ (fixed point regime, $n_{\rm COM}\to1/\sqrt{\lambda_*}$). On
realistic Type~IIIa trajectories the cosmological constant grows faster than in this model
before settling at the fixed point, so that $n_{\rm COM}(k)$ first rises, reaches a maximum at a
turning scale $k_T$, and then decreases to its fixed point plateau (Fig.~\ref{fig:nCOM}).

Two effects compete here. Increasing $k$ tends to ``zoom in'' because the cutoff selects modes
with larger eigenvalues. At the same time, near the fixed point $\Lambda_k\propto k^2$ makes the
self-consistent spacetime shrink, $L_k\propto k^{-1}$. For the cutoff mode these effects
compensate: $n_{\rm COM}\sim kL_k$ approaches a constant. Thus the quantum geometry readjusts
while the probe is refined.

This is the key conceptual distinction:
\begin{equation}
    \text{large RG scale }k
    \not\equiv
    \text{unlimited physical resolution}
\end{equation}
in a background-independent theory. The labels UV and IR are unambiguously defined by the
position along the RG trajectory, but their usual interpretation in terms of short and long
wavelengths may fail.

\paragraph{The cosmological constant problem revisited.}

The usual argument~\cite{Weinberg:1988cp,Carroll:2000fy,Martin:2012bt} considers a quantum
field on a fixed Minkowski background and sums its vacuum energies up to a momentum
cutoff $P$,
\begin{equation}
	\rho_{\rm vac}(P)
	=
	\frac12\int_{|\mathbf p|\le P}
	\frac{\dd^3p}{(2\pi)^3}\,|\mathbf p|
	=
	\frac{P^4}{16\pi^2},
\end{equation}
an estimate that goes back to Pauli~\cite{Straumann:2002tv}. For $P\sim\MPl$ it exceeds the
observed vacuum energy density by some $120$ orders of magnitude. The result is then inserted
into Einstein's equation as a contribution $\Delta\Lambda(P)=8\pi G\rho_{\rm vac}(P)$ to the
cosmological constant.

The argument rests on two assumptions that are incompatible in a background-independent
theory~\cite{Pagani:2019vfm,Becker:2020mjl}:
\begin{enumerate}[label=\textbf{(\arabic*)},leftmargin=2.2em,itemsep=2pt]
	\item all modes are classified with one fixed metric;
	\item the vacuum energy of those modes changes the metric through Einstein's equation.
\end{enumerate}
If the metric reacts, the Laplacian, its eigenmodes and the meaning of the cutoff change with
it. The self-consistent backgrounds make the consequence
quantitative~\cite{Pagani:2019vfm,Ferrero:2021xqg}. Measured with one fixed reference metric
$\bar g_0^{\rm sc}$, a mode at the running cutoff $k$ has the momentum
\begin{equation}
	q(k)=k\sqrt{\frac{\Lambda_0}{\Lambda_k}}=\sqrt{\Lambda_0}\,n_{\rm COM}(k),
	\label{eq:q_of_k}
\end{equation}
which is the curve of Fig.~\ref{fig:nCOM} up to a constant factor. It has a maximum
$q_{\max}=q(k_T)$ at the turning scale, so a description on a fixed background exists only
below a scale horizon, $q\le q_{\max}$. Within this range Pagani and Reuter find that the
vacuum energy contribution is bounded~\cite{Pagani:2019vfm,Becker:2020mjl},
\begin{equation}
	\Delta\Lambda
	\sim
	Gq_{\max}^4
	\lesssim
	\Lambda_0,
\end{equation}
because $q_{\max}$ is fixed by the RG trajectory and not by a particle-physics scale. A
contribution of order $P^4$ with $P\gg q_{\max}$ would require the fixed background in a
regime where it no longer represents the theory.

The large curvature generated at large $k$ does not contradict this. In four dimensions the
self-consistent Einstein equation gives
\begin{equation}
	R(\bar g_k^{\rm sc})=4\Lambda_k=4\lambda_k k^2,
	\label{eq:L3_curvature_per_scale}
\end{equation}
which is the curvature seen by a probe with resolving power of order $k^{-1}$. Changing $k$
changes both the probe and the geometry selected by the effective field equation, so a
curvature generated at a large RG scale should not be identified with the curvature measured
on cosmological scales. Strong curvature at short scales leaves the infrared geometry
described by $\Gamma_{k\to0}$ unaffected~\cite{Ferrero:2021xqg,Ferrero:2022hor}.

The vacuum energy version of the cosmological constant problem therefore does not arise in a
background-independent setting: summing vacuum energies on one fixed background and then
letting the sum gravitate is not a consistent calculation there, and comparing an ultraviolet
estimate directly with the observed infrared cosmological constant does not define a
fine-tuning problem. Related analyses with matter fields reach the same
conclusion~\cite{Becker:2020mjl,Banerjee:2023ztr,Ferrero:2024yvw,Ferrero:2025ugd,Freidel:2026wyx}.

\paragraph{The same probe in Lorentzian de Sitter space.}

 The spectral viewpoint was also extended to a Lorentzian self-consistent de Sitter
spacetime \cite{Ferrero:2022hor}. In the expanding Poincar\'e patch,
\begin{equation}
    \dd s_k^2
    =
    -\dd t^2
    +a_k^2(t)\,\dd\mathbf x^2,
    \qquad
    a_k(t)=e^{H_kt},
\end{equation}
with
\begin{equation}
    H_k^2=\frac{\Lambda_k}{3}.
    \label{eq:Hk_Lambda}
\end{equation}
The scale-dependent d'Alembertian defines a Lorentzian spectral problem,
\begin{equation}
    -\Box_k\chi_{\nu,\mathbf p}(x;k)
    =
    F_\nu(k)\chi_{\nu,\mathbf p}(x;k).
\end{equation}
Unlike the Euclidean Laplacian, the d'Alembertian has both timelike and spacelike sectors, so the
ordering of modes is less canonical. Nevertheless, cutoff modes can again be identified by
\begin{equation}
    F_\nu(k)=\pm k^2.
\end{equation}
Their proper wavelength is measured with the self-consistent scale factor,
\begin{equation}
    \lambda_{\rm proper}(t;k)
    =
    \frac{2\pi a_k(t)}{|\mathbf p|}.
\end{equation}

The result parallels the sphere analysis. The backreaction encoded in $H_k$ prevents the ultraviolet
from being interpreted as an unlimited microscope. In the fixed point regime,
\begin{equation}
    H_k\propto k,
\end{equation}
so the ratio of the probe scale to the curvature scale approaches a constant. The effective modes
resolve coherent regions rather than arbitrarily small points. On spatial slices, the geometry can
be described locally by patches whose characteristic size is set by the running Hubble radius,
\begin{equation}
    \ell_H(k)=H_k^{-1}.
\end{equation}
At a given scale, one effective average action gives a useful description inside such a coherent patch, while the entire
spatial slice need not be captured by a single effective description with the same resolution.

This Lorentzian example strengthens the main message. Spectral probes do not measure a geometry
that exists independently of the quantum fields. They are part of a coupled system:
\begin{equation}
    \Gamma_k
    \longrightarrow
    \bar g_k^{\rm sc}
    \longrightarrow
    \Box_k
    \longrightarrow
    \text{cutoff modes and resolving power}.
\end{equation}
The same RG trajectory controls both the dynamics of the probe and the geometry against which the
probe is interpreted.

\begin{keybox}
	\textbf{Vacuum fluctuations and curvature.}
	A background-independent calculation cannot first sum modes using a fixed metric and only
	afterwards let the result curve spacetime. The metric that defines the modes must itself solve
	the scale-dependent tadpole equation. Once this readjustment is included, a description on a
	fixed background exists only up to a maximal momentum, and the vacuum energy accumulated below
	it does not exceed the infrared cosmological constant.
\end{keybox}

\subsection{Discrete approaches and the continuum limit}\label{sec:universality_across}

In statistical physics, the same critical exponents are obtained from lattice simulations,
from the $\epsilon$ expansion and from the FRG, and this agreement is what makes them trusted.
Quantum gravity is approaching the stage where the same test can be applied. Discrete
formulations replace the continuum functional integral by sums over geometric, combinatorial,
group-theoretic, or spin-network data. Their microscopic variables are not related to the
couplings of $\Gamma_k$ by any simple dictionary. What the approaches share is the Wilsonian
question: can the regulator be removed at a continuous phase transition governed by a fixed
point with finitely many relevant directions? The comparison is therefore meaningful at the
level of universal quantities, and if a continuum limit exists this is also where agreement
should be expected.

The basic logic is the one of Section~\ref{sec:wilson}, now read from the lattice side. One
introduces a microscopic regularization with characteristic length scale $a$, computes observables
at finite $a$, and asks whether a continuum limit \eqref{eq:a_to_zero} exists. A nontrivial
continuum limit requires tuning the bare couplings to a critical point where the correlation
length diverges in lattice units, $\xi/a\to\infty$ as in \eqref{eq:xi_over_a}. This is the
discrete counterpart of approaching an RG fixed point: a second-order phase transition is the
natural setting for a continuum limit, because the lattice spacing can then be taken to zero while
physical length scales remain finite \cite{Ambjorn:2012jv,Loll:2019rdj,Schiffer:2025cqc}.

\subsubsection*{Regge calculus and Euclidean dynamical triangulations}

A natural way to formulate quantum gravity without assuming a smooth continuum geometry at all
scales is to replace spacetime by a simplicial complex. Regge calculus~\cite{Regge:1961px,Hamber:2009mt} implements this idea by
approximating a curved manifold with flat simplices joined along their boundaries. The geometry is
encoded in the edge lengths, while curvature is concentrated on lower-dimensional subsimplices,
called hinges. In this discretized setting, the Einstein--Hilbert action is replaced by the Regge
action, written in terms of deficit angles and simplex volumes.

In Euclidean dynamical triangulations~\cite{Ambjorn:1991pq,Ambjorn:1997di,Laiho:2016nlp}, one sums over triangulated geometries of fixed edge length:
\begin{equation}
	Z
	=
	\sum_T
	\frac1{C_T}
	e^{-S_{\rm Regge}[T]}.
\end{equation}
Here $T$ labels triangulations and $C_T$ is a symmetry factor. In four dimensions the
transition between the two phases of the original model is first
order~\cite{Bialas:1996wu,deBakker:1996zx}, and it remains so when a local measure term is
added~\cite{Ambjorn:2013eha,Coumbe:2014nea}. In Euclidean dynamical triangulations the transition line is first order, and it is
an open question whether a continuum limit exists at its
endpoint~\cite{Laiho:2016nlp,Asaduzzaman:2022kxz,Schiffer:2025cqc}.

\subsubsection*{Causal dynamical triangulations}

Causal dynamical triangulations (CDT)~\cite{Ambjorn:2004qm,Ambjorn:2012jv,Loll:2019rdj} modify the sum over geometries by imposing a causal structure. One
sums over triangulations that admit a global foliation and distinguish space-like from time-like
links before analytic continuation. The CDT partition function has the schematic form
\begin{equation}
	Z_{\rm CDT}
	=
	\sum_T
	\frac1{C_T}
	e^{-S_{\rm Regge}^{\rm CDT}[T]}.
\end{equation}
The phase diagram contains regions with different geometric behaviour. Of particular interest is a
semiclassical phase in which the large-scale geometry resembles Euclidean de Sitter space.

The link to asymptotic safety is provided by the phase transitions: a second-order transition
line has been found in the CDT phase diagram~\cite{Ambjorn:2011cg}. A continuum limit may be
defined there, and its critical exponents could then be compared with continuum RG results \cite{Ambjorn:2024qoe}.

CDT also provides one of the best-known indications of dimensional reduction. The spectral
dimension, defined by a diffusion process on the quantum geometry,
\begin{equation}
	D_s(\sigma)
	=
	-2\frac{\dd\log P(\sigma)}{\dd\log\sigma},
\end{equation}
with $P(\sigma)$ the return probability after diffusion time $\sigma$, runs from approximately
four at large distances to approximately two at short distances~\cite{Ambjorn:2005db}. This is not itself a proof of
asymptotic safety, but it is a striking qualitative feature shared by several approaches to
quantum gravity, including the continuum FRG~\cite{Lauscher:2005qz,Carlip:2017eud}.

\subsubsection*{Tensor models and group field theory}

Tensor models generalize matrix models to higher dimensions~\cite{Gurau:2011xp}. Their Feynman diagrams generate
discrete geometries, so the tensor-model partition function can be interpreted as a sum over
triangulations. Group field theories~\cite{Oriti:2006se} enrich this structure by assigning group-theoretic data to
the building blocks. A generic group field theory has fields
\begin{equation}
	\varphi(g_1,\ldots,g_d)
\end{equation}
defined on products of group manifolds, with interactions chosen so that Feynman diagrams
represent gluings of simplices.

These theories also admit RG analyses~\cite{Eichhorn:2013isa,Carrozza:2016vsq,Eichhorn:2018phj}, in which the RG scale may be associated with representation
labels, group Laplacian eigenvalues, or tensor size. The key question is again whether there are
fixed points with finitely many relevant directions, and whether their continuum phases can be
interpreted as extended geometries. Here continuum spacetime is not assumed: it should emerge as a
collective phase of many microscopic building blocks~\cite{BenAchour:2024gir}. One may then ask whether this phase transition is governed by a fixed point with finitely many relevant directions.
\subsubsection*{Loop quantum gravity and spin foams}

Loop quantum gravity starts from a background-independent quantization of geometry in terms of
connection and flux variables~\cite{Ashtekar:2004eh,Thiemann:2007pyv}. Its quantum states are spin networks: graphs labelled by
$\mathrm{SU}(2)$ representations and intertwiners, which encode discrete spectra of geometric
operators such as areas and volumes~\cite{Rovelli:1994ge}. The covariant counterpart is given by spin-foam models~\cite{Engle:2007wy,Perez:2012wv}, where
histories of spin networks are summed over,
\begin{equation}
	Z_{\rm SF}
	=
	\sum_{\mathcal F}
	\sum_{\{j_f,i_e\}}
	A_{\mathcal F}(j_f,i_e),
\end{equation}
with $\mathcal F$ a two-complex and $j_f$, $i_e$ labelling faces and edges. This provides a
path-integral-like sum over quantum geometries, formulated in terms of algebraic and combinatorial
data rather than continuum metrics.

From the Wilsonian point of view the key question is whether coarse graining spin networks or spin
foams leads to a continuum phase governed by a fixed point~\cite{Dittrich:2014ala,Bahr:2016hwc,Thiemann:2020cuq}. This connects loop quantum gravity to
tensor models and group field theory, where spin-foam amplitudes can arise as Feynman diagrams of
a field theory on group manifolds.

\subsubsection*{A common dictionary}

The FRG and the discrete approaches are technically very different, but they share the same
structure:

\begin{center}
	\begin{tabular}{lll}
		\textbf{Continuum FRG} & \textbf{Discrete approaches} & \textbf{Common idea}\\[2mm]
		$\Gamma_k$ & lattice or triangulation action & scale-dependent description\\
		RG scale $k$ & lattice spacing $a$ or tensor cutoff & resolution scale\\
		fixed point & second-order critical point & continuum limit\\
		critical exponents & critical exponents & universal data\\
		relevant directions & relevant bare couplings & physical parameters
	\end{tabular}
\end{center}

Since the first two columns differ, the comparison must be made through the universal quantities
identified in Section~\ref{sec:physical_data}. Different regulators, triangulations, or microscopic actions may flow to the same
universality class. 

\paragraph{Summary.}
What is physical about a gravitational fixed point requires  analyzing four aspects. Field redefinitions
remove the redundant directions of the flow, so that only the essential couplings count as
parameters of the theory. Observables are localized with respect to physical clocks and rods,
since coordinates carry no invariant meaning. On its self-consistent solutions, the effective
average action describes a geometry that changes with the scale, and spectral probes measure
the resolving power of that geometry at each scale. Finally, different microscopic approaches
are compared through their continuum limits and universal quantities, because their
elementary variables do not correspond to one another.

\begin{equation}
    \text{fixed point}
    \longrightarrow
    \text{essential trajectory}
    \longrightarrow
    \Gamma_k
    \longrightarrow
    \bar g_k^{\rm sc}
    \longrightarrow
    \text{relational and spectral observables}
\end{equation}

\bigskip

\refbox{
	essential renormalization group \cite{Wegner:1974sla,Baldazzi:2021ydj,Baldazzi:2021orb,Kawai:2023rgy,Falls:2024noj};
	gauge independence \cite{Falls:2026nuh};
	relational observables \cite{Bergmann:1961wa,Rovelli:1990ph,Rovelli:2001bz,Dittrich:2005kc,Brown:1994py,Giesel:2012rb,Baldazzi:2021fye,Ferrero:2024rvi,Ferrero:2025idz,Ferrero:2025efd,Aguilar-Gutierrez:2026svf};
	composite operators and operator flows \cite{Pagani:2016dof,Ihssen:2025hyl};
	self-consistent backgrounds and spectral flow
	\cite{Pagani:2019vfm,Becker:2020mjl,Ferrero:2021xqg,Ferrero:2022hor,Ferrero:2022dpk,Banerjee:2023ztr,Bonanno:2026bbb};
	cosmological constant problem
	\cite{Weinberg:1988cp,Carroll:2000fy,Martin:2012bt,Straumann:2002tv,Pagani:2019vfm,Becker:2020mjl,Ferrero:2024yvw,Ferrero:2025ugd,Freidel:2026wyx};
	Regge calculus and dynamical triangulations
	\cite{Regge:1961px,Hamber:2009mt,Bialas:1996wu,deBakker:1996zx,Ambjorn:2013eha,Coumbe:2014nea,Laiho:2016nlp,Asaduzzaman:2022kxz,Dai:2023tud};
	causal dynamical triangulations \cite{Ambjorn:2011cg,Ambjorn:2012jv,Loll:2019rdj};
	dimensional reduction \cite{Ambjorn:2005db,Lauscher:2005qz,Carlip:2017eud};
	tensor models and group field theory \cite{Gurau:2011xp,Carrozza:2016vsq,Eichhorn:2018phj};
	loop quantum gravity and spin foams \cite{Perez:2012wv,Dittrich:2014ala,Thiemann:2020cuq,Ferrero:2025est,Ferrero:2026mak}.
}

\section{Tutorial --- Computing non-Gaussian fixed points}\label{sec:tutorial}

All beta functions in this tutorial have the same structure,
\begin{equation}
	\beta \;=\;
	\underbrace{(\text{canonical scaling})}_{\text{dimensional analysis}}
	\;+\;
	\underbrace{(\text{fluctuation term})}_{\text{quantum corrections}} .
	\label{eq:template}
\end{equation}
The canonical term is fixed by the mass dimension of the coupling. It is linear in the coupling
and is present already in the free theory. The fluctuation term starts one power higher,
because each loop brings one more factor of the coupling. A non-Gaussian fixed point is a value
of the coupling at which the two terms cancel, and its stability follows from the slope of the
beta function there,
\begin{equation}
	\theta=-\beta'(g_*),\qquad
	\begin{cases}
		\beta'(g_*)<0\ \Rightarrow\ \theta>0 & \text{relevant (UV-attractive)},\\
		\beta'(g_*)>0\ \Rightarrow\ \theta<0 & \text{irrelevant (UV-repulsive)}.
	\end{cases}
	\label{eq:slope-rule}
\end{equation}
In each part we therefore determine the same two quantities: the zero of the beta function and
its slope at that zero.

\phantomsection
\subsection*{Part A --- The fixed point in $2+\epsilon$ dimensions}
\addcontentsline{toc}{subsection}{Part A --- $2+\epsilon$ dimensions}
Consider the beta function
\begin{equation}
	\beta_g=\epsilon\,g-b\,g^2
	\label{eq:tut_beta_2eps}
\end{equation}
in $d=2+\epsilon$ dimensions, with $b>0$.
\begin{enumerate}[label=\textbf{(\alph*)},leftmargin=1.8em,itemsep=1pt]
	\item Find and classify the fixed points.
	\item Linearize the flow around each fixed point. Compute the critical exponents and the
	dimension of the UV critical surface, $\dim\mathcal S_{\rm UV}$.
	\item Write the beta function in the form
	\begin{equation}
	\beta_g=\bigl(\epsilon+\eta(g)\bigr)\,g
	\end{equation}
	and read off the anomalous dimension $\eta(g)$. Evaluate $\eta$ at the non-Gaussian fixed
	point and compare with the gravitational result of Part~C,
	\begin{equation}
	\eta_N(g_*)=-(d-2).
	\end{equation}
\end{enumerate}
 In $d=2+\epsilon$ Newton's constant carries mass dimension $[G]=2-d=-\epsilon$, so the dimensionless
coupling is $g=G\,k^{\epsilon}$. If $G$ did not run at all, $g$ would still flow, purely by
dimensional analysis:
\begin{equation}
	\beta_g=\dt g=k\frac{\dd}{\dd k}\big(G\,k^{\epsilon}\big)=\epsilon\,G\,k^{\epsilon}=\epsilon\,g .
\end{equation}
The linear term therefore comes from canonical scaling alone. Its positive sign at $g=0$ is
the RG form of non-renormalizability: $g$ grows towards the ultraviolet. Graviton loops add
corrections, and since each loop brings one factor of $G\propto g$, the one-loop term is
quadratic, $\beta_g=\epsilon g-b\,g^2+O(g^3)$. Higher loops contribute higher powers of $g$,
which are negligible for small $\epsilon$. The coefficient $b$ is the only dynamical input.
It is positive, which means that gravity antiscreens, in analogy with asymptotic freedom, and
this allows a fixed point at positive $g$. As a function of $g$, $\beta_g=g(\epsilon-bg)$ is
a downward parabola through the origin with a second zero at $g_*=\epsilon/b$, shown in the
right panel of Fig.~\ref{fig:beta}. The one-loop result can be trusted only for small
$\epsilon$. Extrapolating to $\epsilon=2$, that is $d=4$, is not controlled, because higher
loops and the conformal mode become important. This is the reason for turning to the FRG in
Parts~B and~C, which does not rely on $\epsilon$ being small.
\begin{solbox}
\textbf{Solution.}
\textbf{(a)} The fixed point condition
\begin{equation}
\beta_g=g\,(\epsilon-bg)=0
\end{equation}
has two solutions,
\begin{equation}
g_*=0 \quad\text{(Gaussian)},
\qquad
g_*=\frac{\epsilon}{b} \quad\text{(non-Gaussian)}.
\end{equation}

\textbf{(b)} The derivative of the beta function is
\begin{equation}
\beta_g'(g)=\epsilon-2bg .
\end{equation}
At the Gaussian fixed point
\begin{equation}
\beta_g'(0)=\epsilon>0
\qquad\Longrightarrow\qquad
\theta=-\epsilon<0 ,
\end{equation}
so the coupling is irrelevant, and $g$ flows away from zero towards the UV. At the
non-Gaussian fixed point
\begin{equation}
\beta_g'\!\left(\frac{\epsilon}{b}\right)=-\epsilon
\qquad\Longrightarrow\qquad
\theta=\epsilon>0 ,
\end{equation}
so the coupling is relevant and the fixed point is UV-attractive. The interacting fixed
point is therefore the UV fixed point, with a one-dimensional critical surface. The two
fixed points have opposite stability because the slope of a parabola changes sign between
its two zeros.

\textbf{(c)} Writing the beta function as
\begin{equation}
\beta_g=\bigl(\epsilon+\eta(g)\bigr)\,g ,
\qquad
\eta(g)=-bg ,
\end{equation}
identifies the anomalous dimension $\eta$. For $g_*\neq0$ the fixed point condition requires
\begin{equation}
{\eta(g_*)=-\epsilon} ,
\end{equation}
so the anomalous scaling cancels the canonical dimension $\epsilon$ of $g=Gk^{\epsilon}$.
This is the same statement as
\begin{equation}
\eta_N(g_*)=-(d-2)
\end{equation}
in Part~C, with $\epsilon=d-2$. At any non-Gaussian fixed point the dimensionful coupling
runs in such a way that the dimensionless coupling stays constant.
\end{solbox}

\phantomsection
\subsection*{Part B --- The Wilson--Fisher fixed point from the FRG}
\addcontentsline{toc}{subsection}{Part B --- Wilson--Fisher fixed point}
Work in the local potential approximation,
\begin{equation}
	\Gk[\phi]
	=
	\int\dd^dx\,
	\left[\half(\partial\phi)^2+U_k(\phi)\right],
	\label{eq:LPA_ansatz}
\end{equation}
with the optimized (Litim) regulator~\cite{Litim:2001up,Litim:2002cf}
\begin{equation}
	\Rk(q^2)=(k^2-q^2)\,\theta(k^2-q^2).
	\label{eq:Litim_regulator}
\end{equation}

\begin{enumerate}[label=\textbf{(\alph*)},leftmargin=1.8em,itemsep=2pt]
	\item Show that the Wetterich equation reduces to a closed flow equation for the potential,
	\begin{equation}
		\dt U_k(\phi)=\frac{c_d\,k^{d}}{\,1+U_k''(\phi)/k^2\,},
		\qquad c_d=\frac{1}{(4\pi)^{d/2}\,\Gamma(d/2+1)} .
		\label{eq:LPAflow}
	\end{equation}
	\item Introduce the dimensionless variables
	\begin{equation}
	\phi=k^{(d-2)/2}\,\tilde\phi,
	\qquad
	U_k(\phi)=k^d\,u_t(\tilde\phi),
	\end{equation}
	and derive the dimensionless flow equation. Find the Gaussian fixed point and recover the
	canonical scaling dimensions of the operators $\phi^{2n}$. Which of them are relevant in
	$d=4$, and which in $d=3$?
	\item In $d=4-\epsilon$, truncate the potential to a mass term and a quartic term,
	\begin{equation}
	u(\tilde\phi)
	=
	\half\,\tilde m^2\,\tilde\phi^2
	+\frac{1}{4!}\,\tilde\lambda\,\tilde\phi^4 ,
	\end{equation}
	and derive the beta functions $\beta_{\tilde m^2}$ and $\beta_{\tilde\lambda}$. Find the
	Wilson--Fisher fixed point~\cite{Wilson:1971dc}.
	\item Linearize the flow around the Wilson--Fisher fixed point. Compute the relevant
	critical exponent $\theta_+$ and the correlation-length exponent
	\begin{equation}
	\nu=\frac{1}{\theta_+}.
	\end{equation}
\end{enumerate}

\begin{solbox}
	\textbf{Solution.}
	\textbf{(a)} In the local potential approximation the second functional derivative is
	\begin{equation}
	\Gk^{(2)}(q)=q^2+U_k''(\phi).
	\end{equation}
	For the Litim regulator and $q^2<k^2$,
	\begin{equation}
	q^2+\Rk(q^2)=k^2,
	\qquad
	\dt\Rk(q^2)=2k^2,
	\end{equation}
	and both vanish for $q^2>k^2$. The momentum integral is therefore the volume of a ball of
	radius $k$,
	\begin{equation}
	\dt U_k
	=
	\half\int_{q^2<k^2}\frac{\dd^dq}{(2\pi)^d}\,\frac{2k^2}{k^2+U_k''}
	=
	\frac{k^2}{k^2+U_k''}\,
	\frac{k^{d}}{(4\pi)^{d/2}\,\Gamma(d/2+1)}
	=
	\frac{c_d\,k^d}{1+U_k''/k^2}.
	\end{equation}
	
	\textbf{(b)} With primes denoting derivatives with respect to $\tilde\phi$, the dimensionless
	flow equation is
	\begin{equation}
	\dt u = -d\,u + \frac{d-2}{2}\,\tilde\phi\,u' + \frac{c_d}{1+u''}.
	\end{equation}
	The first two terms are canonical scaling, the analogue of $\epsilon g$ in Part~A, and the
	last term is the loop contribution, as in \eqref{eq:template}. Its denominator is a threshold
	factor: a mode with $u''\gg1$ no longer contributes to the flow. The Gaussian fixed point has
	\begin{equation}
	u_*''=0.
	\end{equation}
	The coupling $\lambda_{2n}$ of the operator $\phi^{2n}$ has mass dimension
	\begin{equation}
	[\lambda_{2n}]=d-n(d-2),
	\end{equation}
	so it is relevant for $n<d/(d-2)$. In $d=4$ only the mass term ($n=1$) is relevant and
	$\phi^4$ is marginal. In $d=3$ both $n=1$ and $n=2$ are relevant and $\phi^6$ is marginal.
	This is ordinary power counting.
	
	\textbf{(c)} With
	\begin{equation}
	u''=\tilde m^2+\half\,\tilde\lambda\,\tilde\phi^2 ,
	\end{equation}
	expanding $1/(1+u'')$ in powers of $\tilde\phi$ and comparing coefficients gives
	\begin{equation}
	\beta_{\tilde m^2}=-2\,\tilde m^2-\frac{c_d\,\tilde\lambda}{(1+\tilde m^2)^2},
	\qquad
	\beta_{\tilde\lambda}=(d-4)\,\tilde\lambda+\frac{6\,c_d\,\tilde\lambda^2}{(1+\tilde m^2)^3}.
	\end{equation}
	The beta function of $\tilde\lambda$ has the same structure as in Part~A: a linear canonical
	term, here $(d-4)\tilde\lambda=-\epsilon\tilde\lambda$, and a quadratic loop term. As a check,
	for $d=4$ and $\tilde m^2\to0$ one has $c_4=1/(32\pi^2)$ and
	\begin{equation}
	\beta_{\tilde\lambda}=\frac{3\,\tilde\lambda^2}{16\pi^2},
	\end{equation}
	which is the one-loop result. In $d=4-\epsilon$ there is, besides the Gaussian fixed point,
	the Wilson--Fisher fixed point. To leading order in $\epsilon$,
	\begin{equation}
	\tilde\lambda_*=\frac{\epsilon}{6c_4}=\frac{16\pi^2}{3}\,\epsilon,
	\qquad
	\tilde m^2_*=-\frac{c_4\,\tilde\lambda_*}{2}=-\frac{\epsilon}{12}.
	\end{equation}
	
	\textbf{(d)} The stability matrix has the entries
	\begin{equation}
	\begin{gathered}
		\frac{\partial\beta_{\tilde m^2}}{\partial\tilde m^2}=-2+\frac{2c_d\tilde\lambda}{(1+\tilde m^2)^3},
		\qquad
		\frac{\partial\beta_{\tilde m^2}}{\partial\tilde\lambda}=-\frac{c_d}{(1+\tilde m^2)^2},\\[4pt]
		\frac{\partial\beta_{\tilde\lambda}}{\partial\tilde m^2}=-\frac{18c_d\tilde\lambda^2}{(1+\tilde m^2)^4},
		\qquad
		\frac{\partial\beta_{\tilde\lambda}}{\partial\tilde\lambda}=(d-4)+\frac{12c_d\tilde\lambda}{(1+\tilde m^2)^3}.
	\end{gathered}
	\end{equation}
	At the Wilson--Fisher fixed point, to first order in $\epsilon$, the diagonal entries are
	\begin{equation}
	-2+\frac{\epsilon}{3}
	\qquad\text{and}\qquad
	-\epsilon+2\epsilon=\epsilon ,
	\end{equation}
	and the product of the off-diagonal entries is of order $\epsilon^2$. The eigenvalues are
	therefore the diagonal entries, and the critical exponents are
	\begin{equation}
	\theta_+ = 2-\frac{\epsilon}{3}+O(\epsilon^2),
	\qquad
	\theta_-=-\epsilon+O(\epsilon^2).
	\end{equation}
	The direction that was marginal at the Gaussian fixed point has become irrelevant, and one
	relevant direction remains. Its exponent determines
	\begin{equation}
	\nu=\frac{1}{\theta_+}=\frac12+\frac{\epsilon}{12}+O(\epsilon^2),
	\end{equation}
	the standard Wilson--Fisher result. For $\epsilon=1$, that is $d=3$, this gives
	$\nu\approx0.58$, to be compared with the Ising value $\nu\approx0.63$; the agreement improves
	beyond the local potential approximation. The scalar model thus has a non-Gaussian fixed point
	with a finite number of relevant directions and computable exponents, which is the mechanism
	that asymptotic safety proposes for gravity.
\end{solbox}

\phantomsection\label{sec:partC}
\subsection*{Part C --- The Einstein--Hilbert fixed point and its essential coupling}
\addcontentsline{toc}{subsection}{Part C --- Einstein--Hilbert fixed point and essential coupling}

We now turn to gravity. The evaluation of the traces for the Einstein--Hilbert truncation was
described in Lecture~\ref{sec:L2}. The aim of this part is to understand the
structure of the result and to extract the fixed point from
it~\cite{Reuter:1996cp,Litim:2003vp,Codello:2008vh}. In four dimensions, with
\begin{equation}
	g=k^2G_k,
	\qquad
	\lambda=\frac{\Lambda_k}{k^2},
	\qquad
	\eta_N=\partial_t\ln G_k ,
\end{equation}
the flow is
\begin{align}
	\beta_g
	&=
	(2+\eta_N)\,g,
	\label{eq:tutorial_beta_g}
	\\
	\beta_\lambda
	&=
	-(2-\eta_N)\,\lambda
	+g\bigl[L_1(\lambda)+\eta_NL_2(\lambda)\bigr],
	\label{eq:tutorial_beta_lambda}
	\\
	\eta_N
	&=
	\frac{gB_1(\lambda)}{1-gB_2(\lambda)}.
	\label{eq:tutorial_eta}
\end{align}
For the optimized cutoff and harmonic gauge the four functions
are~\cite{Reuter:2012id,Reuter:2019byg}
\begin{equation}
	\begin{aligned}
		L_1(\lambda)
		&=\frac{1}{2\pi}\left[\frac{5}{1-2\lambda}-4\right],
		&
		L_2(\lambda)
		&=-\frac{5}{12\pi}\,\frac{1}{1-2\lambda},
		\\[4pt]
		B_1(\lambda)
		&=\frac{1}{3\pi}\left[\frac{5}{1-2\lambda}-\frac{9}{(1-2\lambda)^2}-7\right],
		&
		B_2(\lambda)
		&=-\frac{1}{6\pi}\left[\frac{5}{2(1-2\lambda)}-\frac{3}{(1-2\lambda)^2}\right].
	\end{aligned}
	\label{eq:tutorial_LB}
\end{equation}

\begin{enumerate}[label=\textbf{(\alph*)},leftmargin=1.8em,itemsep=2pt]
	
	\item  Compare \eqref{eq:tutorial_beta_g} and
	\eqref{eq:tutorial_beta_lambda} with the template \eqref{eq:template}. Which terms are
	canonical scaling, and which come from fluctuations? Why do all fluctuation terms vanish
	for $g\to0$? Expand $\beta_g$ to second order in $g$ at $\lambda=0$ and compare with
	Part~A.
	
	\item  The regulator of the graviton is proportional to the
	wave-function normalization $Z_{N,k}\propto G_k^{-1}$. Explain why $\eta_N$ then appears
	on both sides of its own equation, and how this leads to the form
	\eqref{eq:tutorial_eta}. What does the denominator add to the one-loop result of Part~A?
	
	\item  All four functions in \eqref{eq:tutorial_LB} depend on
	$\lambda$ through powers of $1/(1-2\lambda)$. Where does this factor come from? What
	happens for $\lambda\to1/2$, and how should it be interpreted?
	
	\item  Show that at any non-Gaussian fixed point
	\begin{equation}
		{\eta_{N*}=-2},
		\label{eq:tutorial_eta_fixed}
	\end{equation}
	whatever the functions $L_i$ and $B_i$ are. What does this imply for the running of $G_k$
	and for the graviton propagator at large momenta?
	
	\item Evaluate the Einstein--Hilbert action
	\begin{equation}
		\Gamma_k[g]
		=
		\frac{1}{16\pi G_k}
		\int\dd^4x\,\sqrt g\,\bigl(-R+2\Lambda_k\bigr)
		\label{eq:tutorial_EH_ansatz}
	\end{equation}
	on its four-sphere solution $R_{\mu\nu}=\Lambda_k g_{\mu\nu}$, and show that
	\begin{equation}
		\Gamma_k^{\text{on-shell}}
		=
		-\frac{3\pi}{\tau},
		\qquad
		\tau=G_k\Lambda_k=g\lambda .
		\label{eq:tutorial_onshell}
	\end{equation}
	What does this say about the two couplings (Section~\ref{sec:physical_data})? Is
	$\beta_\tau=\lambda\beta_g+g\beta_\lambda$ a function of $\tau$ alone?
	
	\item Solve $\beta_g=\beta_\lambda=0$ numerically for
	the functions \eqref{eq:tutorial_LB} and give $\lambda_*$, $g_*$ and $\tau_*$. Compute
	the critical exponents from the stability matrix
	\begin{equation}
		B_{ij}=\frac{\partial\beta_i}{\partial g_j}\bigg|_{*},
		\qquad
		g_i=(g,\lambda).
	\end{equation}
	What is $\dim\mathcal S_{\rm UV}$, and what does a complex pair of exponents mean for the
	trajectories near the fixed point? Which of your results would change with a different
	regulator or gauge?
	
\end{enumerate}

\begin{solbox}
	\textbf{Solution.}
	
	\textbf{(a)} The terms $2g$ and $-2\lambda$ are canonical scaling: they follow from the
	mass dimensions $-2$ of $G_k$ and $+2$ of $\Lambda_k$. All other terms come from
	fluctuations. They are proportional to $g$, directly or through $\eta_N$, because every
	graviton loop carries one factor of Newton's coupling, and at the scale $k$ the
	dimensionless loop-counting parameter is $G_kk^2=g$. At $\lambda=0$,
	\begin{equation}
	\beta_g=2g+B_1(0)\,g^2+O(g^3)=2g-\frac{11}{3\pi}\,g^2+O(g^3),
	\end{equation}
	which is the parabola of Part~A with $\epsilon=2$ and $b=11/(3\pi)>0$: gravity
	antiscreens.
	
	\textbf{(b)} The right-hand side of the flow equation contains $\partial_t\Rk$. Since
	$\Rk\propto Z_{N,k}$, this derivative has a part proportional to
	$\partial_t\ln Z_{N,k}=-\eta_N$. The term of the flow equation that determines $\eta_N$
	is therefore itself linear in $\eta_N$,
	\begin{equation}
	\eta_N=gB_1(\lambda)+gB_2(\lambda)\,\eta_N ,
	\end{equation}
	and solving for $\eta_N$ gives \eqref{eq:tutorial_eta}. Expanded in $g$,
	\begin{equation}
	\eta_N=gB_1\bigl(1+gB_2+g^2B_2^2+\dots\bigr),
	\end{equation}
	so the denominator resums contributions of all orders in $g$. The one-loop result of
	Part~A corresponds to the first term only.
	
	\textbf{(c)} In the second variation of the Einstein--Hilbert action the cosmological
	constant appears together with the kinetic operator in the combination
	$-\bar\nabla^2-2\Lambda_k$, like a negative mass term. For the modes below the cutoff the
	regulator replaces $-\bar\nabla^2$ by $k^2$, so the regularized inverse propagator is
	\begin{equation}
	k^2-2\Lambda_k=k^2\,(1-2\lambda),
	\end{equation}
	and every propagator in a trace contributes one factor $1/(1-2\lambda)$. For
	$\lambda\to1/2$ this inverse propagator vanishes: the cutoff no longer suppresses the
	infrared modes and the beta functions diverge. The singularity marks the boundary of the
	region in which the truncation can be trusted, and is not expected to be a property of the
	exact flow.
	
	\textbf{(d)} At a fixed point with $g_*\neq0$,
	\begin{equation}
	0=\beta_g=(2+\eta_{N*})\,g_*
	\qquad\Longrightarrow\qquad
	\eta_{N*}=-2 ,
	\end{equation}
	and only the form of \eqref{eq:tutorial_beta_g} was used. Newton's coupling then runs as
	$G_k=g_*/k^2$, which cancels its canonical dimension, and the dressed graviton propagator
	behaves as
	\begin{equation}
	\mathcal G(p)\sim\frac{1}{p^{2-\eta_N}}=\frac1{p^4}
	\qquad(p\to\infty).
	\end{equation}
	It falls off faster than the canonical $1/p^2$, as in higher-derivative
	gravity~\cite{Stelle:1976gc}, and this is related to the dimensional reduction
	$D_s\to2$~\cite{Lauscher:2005qz} discussed in Lecture~3.
	
	\textbf{(e)} On the solution $R=4\Lambda_k$, so the integrand is $-2\Lambda_k$. The
	four-sphere of radius $r$ has $R=12/r^2$, hence $r^2=3/\Lambda_k$, and volume
	$8\pi^2r^4/3=24\pi^2/\Lambda_k^2$. Therefore
	\begin{equation}
	\Gamma_k^{\text{on-shell}}
	=
	\frac{1}{16\pi G_k}\,(-2\Lambda_k)\,\frac{24\pi^2}{\Lambda_k^2}
	=
	-\frac{3\pi}{G_k\Lambda_k}.
	\end{equation}
	On shell the two couplings enter only through $\tau$. The other combination can be
	absorbed into the normalization of the metric and is redundant. The beta function
	\begin{equation}
	\beta_\tau
	=
	2\eta_Ng\lambda
	+g^2\bigl[L_1(\lambda)+\eta_NL_2(\lambda)\bigr]
	\end{equation}
	depends on $g$ and $\lambda$ separately, so the flow of $\tau$ does not close in this
	scheme. In the essential scheme of Lecture~3 the redundant combination is removed by a
	field redefinition, and the flow is formulated for $\tau$ alone.
	
	\textbf{(f)} A numerical root search gives
	\begin{equation}
	\lambda_*\simeq0.193,
	\qquad
	g_*\simeq0.707,
	\qquad
	\tau_*\simeq0.137 ,
	\end{equation}
	the non-Gaussian fixed point of Fig.~\ref{fig:EH_flow}. Alternatively, one inserts
	$\eta_{N*}=-2$ and eliminates $g_*$, which leaves the cubic equation
	$14x^3-41x^2+59x-24=0$ for $x=1-2\lambda_*$. It has a single real root, $x\simeq0.614$,
	so the fixed point is unique in this truncation. The stability matrix is
	\begin{equation}
	B
	\simeq
	\begin{pmatrix}
		-2.34 & -10.44\\
		\phantom{-}0.96 & -0.61
	\end{pmatrix},
	\end{equation}
	and the critical exponents $\theta=-\operatorname{eig}(B)$ are
	\begin{equation}
	\theta_{1,2}\simeq1.48\pm3.04\,i .
	\end{equation}
	The real part is positive, so both directions are relevant and
	$\dim\mathcal S_{\rm UV}=2$. The imaginary part means that perturbations behave as
	$k^{-\theta'}\cos(\theta''\ln k+\delta)$: the trajectories spiral into the fixed point as
	$k\to\infty$, as in Fig.~\ref{fig:EH_flow}. The values of $\lambda_*$, $g_*$ and
	$\theta_{1,2}$ depend on the regulator and the gauge. The existence of the fixed point,
	$\eta_{N*}=-2$ and the two relevant directions do not, and $\tau_*$ is found to vary much
	less between schemes than $g_*$ and $\lambda_*$
	separately~\cite{Lauscher:2001ya,Reuter:2001ag}.
\end{solbox}

\paragraph{Summary of the three parts.}
The table collects the three computations in the form \eqref{eq:template}. Part~A shows the
mechanism analytically, Part~B shows it in a theory that is well understood and can be compared
with experiment, and Part~C shows the same mechanism in four-dimensional gravity.
\smallskip

\begin{center}\small
	\renewcommand{\arraystretch}{1.3}
	\begin{tabular}{@{}l l l l@{}}
		\hline
		& canonical  & fluctuation term & non-Gaussian fixed point \\
		\hline
		\textbf{A}\;\, $2+\epsilon$
		& $\epsilon\,g$
		& $-b\,g^2$ \; (one loop)
		& $g_*=\epsilon/b$ \\
		\textbf{B}\;\, scalar LPA
		& $-d\,u+\tfrac{d-2}{2}\tilde\phi\,u'$
		& $c_d/(1+u'')$ \; 
		& Wilson--Fisher \\
		\textbf{C}\;\, Einstein--Hilbert
		& $2\,g,\ -2\lambda$
		& $\eta_N\,g,\ g\,[L_1+\eta_NL_2]$ \; 
		& $(g_*,\lambda_*)\simeq(0.71,\,0.19)$ \\
		\hline
	\end{tabular}
\end{center}
Parts~A and~B each have one relevant direction. The Einstein--Hilbert system of Part~C has
two, with a complex pair of critical exponents, so that trajectories spiral into the fixed
point. In all three cases the fixed point arises from the balance between canonical scaling
and fluctuations, which in gravity is expressed by $\eta_{N*}=-2$.
	
	\phantomsection
	\section*{Conclusion and outlook}
	\addcontentsline{toc}{section}{Conclusion and outlook}
	\label{sec:conclusion}
	
In these lecture notes we have used the renormalization group to study gravity as a quantum field
theory of the metric: its ultraviolet completion, the role of the background in defining a
scale, and the physical content of the resulting fixed point. The free theory cannot be the ultraviolet completion of gravity, since Newton's coupling is
irrelevant at the Gaussian fixed point. Asymptotic safety proposes a non-Gaussian fixed point
with finitely many relevant directions in its place. The functional renormalization group provides evidence for
	such a fixed point. It is found in the Einstein--Hilbert truncation and persists when
	higher-curvature operators  and matter are included, and it is also seen
	in Lorentzian formulations.
	
	The existence of a fixed point does not yet say what the theory predicts, and
	Lecture~\ref{sec:L3} discussed three steps in that direction. First, the essential renormalization
	group removes the couplings that can be changed by field redefinitions, which in the
	Einstein--Hilbert sector leaves the single combination $\tau=G\Lambda$. Second, relational observables
	give a diffeomorphism-invariant meaning to localized measurements. Third, on self-consistent
	backgrounds the scale $k$ and the physical resolution are no longer the same: the resolving
	power of the cutoff modes saturates near the fixed point, and the usual estimate of the vacuum
	energy contribution to the cosmological constant, which assumes a fixed background, does not
	apply.
	
Current work aims at making the results independent of the technical choices that enter a
calculation. Approximate flows depend on how the cutoff is implemented, on the gauge and on
the variables used to describe the metric. One strategy is to follow only those couplings
that can affect
observables~\cite{Baldazzi:2021ydj,Baldazzi:2021orb,Kawai:2023rgy,Baldazzi:2023pep,Falls:2024noj},
and results have been obtained that do not depend on the
gauge~\cite{Falls:2026nuh} or on the form of the
cutoff~\cite{Bonanno:2026uuz}. The background metric is a further such choice.
Its influence can be kept under control by treating background and fluctuations
separately~\cite{Litim:2002hj,Manrique:2009uh,Becker:2014qya,Christiansen:2015rva,Dietz:2015owa,Labus:2016lkh,Pawlowski:2020qer},
or it can be avoided altogether by defining the scale with respect to physical reference
fields~\cite{Ferrero:2024rvi,Ferrero:2025idz,Ferrero:2025efd,Aguilar-Gutierrez:2026svf}
or through the geometry
itself~\cite{Pagani:2019vfm,Becker:2020mjl,Ferrero:2021xqg,Ferrero:2022hor,Banerjee:2023ztr,Bonanno:2026bbb,Ferrero:2026mak}.
Finally, the Euclidean results are being complemented by flows formulated directly in
Lorentzian
signature~\cite{Manrique:2011jc,Rechenberger:2012dt,Biemans:2016rvp,Bonanno:2021squ,Fehre:2021eob,DAngelo:2022vsh,DAngelo:2023wje,Saueressig:2023tfy,Korver:2024sam,Ferrero:2024rvi,DAngelo:2025yoy,Wang:2026pgo}.
These developments prepare the computation of observables in quantum
gravity.
	
	Asymptotic safety makes contact with other approaches to quantum gravity at several points. At
	low energies it must reproduce the effective field theory of
	gravity~\cite{Donoghue:1994dn,Burgess:2003jk}. On the lattice the fixed point should appear as a continuous phase
	transition. Causal dynamical triangulations have a second-order transition
	line~\cite{Ambjorn:2011cg}, while for Euclidean dynamical triangulations the existence of a
	critical point is still under study~\cite{Laiho:2016nlp,Asaduzzaman:2022kxz}. Tensor models and
	group field theories ask the same question for discrete building
	blocks~\cite{Eichhorn:2018phj,Carrozza:2016vsq}. Relational flows connect the fixed point to
	the reduced phase space of canonical quantum
	gravity~\cite{Ferrero:2024rvi,Ferrero:2025idz,Ferrero:2025efd}, and the coarse graining of spin
	networks and spin foams poses the Wilsonian question within loop quantum
	gravity~\cite{Dittrich:2014ala,Bahr:2016hwc,Thiemann:2020cuq,Ferrero:2026mak}. Whether these
	approaches describe the same continuum theory~\cite{BenAchour:2024gir} can be decided only by
	comparing universal quantities.
	
	For a long time the central question of asymptotic safety was whether the fixed point exists.
	The evidence collected over the last decades has moved the emphasis to a different question:
	what the fixed point implies for observables and for the geometry of spacetime. Most of the
	directions discussed above are attempts to answer it.

\section*{Acknowledgements}
I would like to thank the Mainz Institute for Theoretical Physics (MITP) and the organizers of
the MITP Summer School 2026 ``Topics in Theoretical and Mathematical Physics'' for the invitation
to lecture and for their hospitality and support. I am grateful to all the participants of the
school for their questions and for helping to create a very pleasant and stimulating atmosphere.

\paragraph{Use of AI tools.}
These notes are based on the author's lectures. Claude (Anthropic) was used to assist with proofreading and the preparation of figures. The author has reviewed the resulting material and takes full responsibility for the manuscript.

\bibliography{mitpnotes}

\end{document}